\documentclass[
    10pt,aps,physrev,twocolumn,nofootinbib,nobibnotes,bibnotes,superscriptaddress,
    preprintnumbers,floatfix,
]{revtex4-2}
\usepackage[T1]{fontenc}
\usepackage{amsmath}
\usepackage{mathtools}
\usepackage{wasysym}
\usepackage{dsfont}
\usepackage{amsfonts}
\usepackage{booktabs}
\usepackage{siunitx}
\usepackage{wasysym}
\DeclareMathOperator{\Tr}{Tr}
\DeclareMathOperator{\ordersymbol}{O}
\usepackage{braket}
\usepackage{graphicx}
\usepackage{comment}
\usepackage{multirow}
\usepackage{wrapfig}
\usepackage{float} 
\usepackage[
  colorlinks=true,
  linkcolor=blue,
  citecolor=blue,
  urlcolor=blue
]{hyperref}

\NewDocumentCommand\bs{ m }{\boldsymbol{#1}}

\NewDocumentCommand\I{}{\mathrm{i}}
\NewDocumentCommand\e{ m }{\mathrm{e}^{#1}}

\newcommand{\lp}{\left(}
\newcommand{\rp}{\right)}

\newcommand{\lcb}{\left\{}
\newcommand{\rcb}{\right\}}

\newcommand{\la}{\left\langle}
\newcommand{\ra}{\right\rangle}

\newcommand{\diff}{\mathop{}\!\mathrm{d}}
\newcommand{\der}[1]{{\frac{\mathrm{d}}{\mathrm{d}#1}}}

\newcommand{\genericOp}{\mathcal{O}}
\newcommand{\Nf}{N_{\mathrm{f}}}
\newcommand{\transverse}{\perp}
\newcommand{\Vt}{V_\transverse}
\newcommand{\At}{A_\transverse}
\newcommand{\MSbar}{{\overline{\text{MS}}}}

\begin{document}

\title{Non-static mesonic screening masses in QCD at very high temperatures}

\newcommand\AffiliationTextUnimib{Dipartimento di Fisica, Università di Milano-Bicocca, Piazza della Scienza 3, 20126 Milan, Italy}
\newcommand\AffiliationTextInfnMib{INFN, Sezione di Milano-Bicocca, Piazza della Scienza 3, 20126 Milan, Italy}
\newcommand\AffiliationTextCern{Theoretical Physics Department, CERN, 1211 Geneva 23, Switzerland}
\newcommand\AffiliationTextRIKEN{RIKEN Center for Computational Science (R-CCS),\\
7-1-26, Minatojima Minamimachi, Kobe 650-0047, Japan}

\author{Marco Cè}
\affiliation{\AffiliationTextUnimib}
\affiliation{\AffiliationTextInfnMib}

\author{Leonardo Giusti}

\affiliation{\AffiliationTextUnimib}
\affiliation{\AffiliationTextInfnMib}
\affiliation{\AffiliationTextCern}

\author{Michele Pepe}
\affiliation{\AffiliationTextInfnMib}

\author{Pietro Rescigno}
\affiliation{\AffiliationTextRIKEN}

\preprint{CERN-TH-2026-229}

\date{\today}

\begin{abstract}
    We determine mesonic screening masses in the non-static Matsubara sectors of QCD with $\Nf=3$ massless quark flavors in the temperature range spanning from \qty{1}{\GeV} to \qty{165}{GeV}.
    The calculations are carried out by Monte Carlo simulations of lattice QCD with $O(a)$-improved Wilson fermions by exploiting a recently proposed strategy to study QCD non-perturbatively at very high temperature.
    The mesonic correlation functions are computed using random sources, which are particularly efficient at finite temperature, enabling a highly precise determination of the screening correlators.
    Very large spatial extensions are considered in order to have negligible finite volume effects.
    For each temperature, we have simulated up to four values of the lattice spacing, in order to perform the continuum limit extrapolation with confidence.
    A comprehensive set of results is reported for the pseudoscalar and the vector channels in the first two non-static Matsubara sectors together with a significantly improved determination of static screening masses and their hyperfine splitting.
    Chiral symmetry restoration manifests itself through the degeneracy of the vector and axial-vector channels and of the scalar and pseudoscalar ones.
    A comparison with next-to-leading-order perturbative predictions shows that while the hierarchy of screening masses is qualitatively reproduced, significant deviations persist across the entire temperature range explored.
    These findings provide evidence that contributions beyond the perturbative ones are required to explain the dynamics of the quark-gluon plasma in the non-static sectors even at these very large temperatures.
    Our results also provide complementary, model-independent constraints on the real-time dynamics of the plasma.
\end{abstract}


\maketitle

\section{Introduction}\label{sec:intro}

Quantum chromodynamics (QCD) at finite temperature $T$ governs the behavior of strongly interacting matter under extreme conditions.
At $T\sim\qty{155}{\MeV}$, it undergoes a crossover above which quarks and gluons form the so-called quark-gluon plasma (QGP).
This state of matter existed in the early Universe microseconds after the Big Bang, and is recreated today in ultrarelativistic heavy-ion collisions at facilities such as the Relativistic Heavy Ion Collider (RHIC) at Brookhaven and the Large Hadron Collider (LHC) at CERN.
A quantitative understanding of the behavior of the QGP from first principles is therefore of central importance both for our understanding of the thermal history of the Universe and for the interpretation of heavy-ion collision data.

Even if QCD is asymptotically free, the perturbative description of its high-temperature phase is hampered by the infrared problem, which limits the calculability of the perturbative series to a finite order in the coupling constant \cite{Linde:1980ts, Ginsparg:1980ef, Appelquist:1981vg}.
The Equation of State (EoS), for instance, has been computed up to $\ordersymbol(g^6)$, the order at which non-perturbative contributions start to appear \cite{Braaten:1995jr, Kajantie:2002wa,Chala:2026net,Kajantie:2026hgd}.
In addition, these series typically converge very slowly.

These facts call for first-principles non-perturbative studies of thermal QCD up to temperatures of the order of the electroweak scale.
To reach these very high temperatures in numerical lattice QCD, a main obstacle is the large hierarchy between $T$ and the typical hadronic scale adopted to renormalize the theory.
However, over the last few years this problem was overcome by introducing a renormalization strategy based on finite-volume renormalization schemes and step-scaling techniques~\cite{Luscher:1991wu,Jansen:1995ck,DallaBrida:2021ddx}.
The strategy has been successfully applied to determine the EoS and the static mesonic and baryonic screening masses in the theory with $\Nf=3$ flavors of massless quarks across a temperature range spanning from \qty{1}{\GeV} to \qty{165}{\GeV} \cite{DallaBrida:2021ddx,Giusti:2024ohu,Bresciani:2025vxw,Bresciani:2025mcu}.
The results revealed that contributions beyond known perturbative ones, including those of non-perturbative origin, remain (very) significant up to $T$ of the order of the electroweak scale~\cite{Giusti:2016iqr,DallaBrida:2021ddx, Bresciani:2025vxw,Bresciani:2025mcu}.

The purpose of this paper is to present the first results for mesonic screening masses in the first two non-static Matsubara sectors of QCD with $\Nf=3$ massless quark flavors in the temperature range spanning from \qty{1}{\GeV} to \qty{165}{GeV}.
We also report a significantly improved determination of static screening masses and their hyperfine splitting, extending the investigation of Ref.~\cite{DallaBrida:2021ddx}.
Preliminary results from this study were reported in Refs.~\cite{Ce:2026qbu,Rescigno:2026fba}.

The non-static screening masses are interesting because they characterize the spatial correlation lengths of non-static fluctuations in the plasma, see for instance Ref.~\cite{Brandt:2014uda}, and they are among the simplest quantities that probe the same dynamics of the QGP that governs real-time observables of direct phenomenological relevance.
Indeed, in the vector channel the finite-temperature spectral function $\rho(\omega, \mathbf{p})$ controls both the emission rates of real photons and lepton pairs \cite{McLerran:1984ay,Weldon:1990iw,Arnold:2001ms} and, through the Kubo relation, the electrical conductivity of the QGP~\cite{Aarts:2007wj}, $\sigma \propto \lim_{\omega\to 0} \rho(\omega, \mathbf{0})/\omega$.
This transport coefficient is relevant for the electromagnetic response of the fireball in heavy-ion collisions \cite{Rapp:2024grb}.
While the extraction of $\rho$ from Euclidean lattice data requires solving an ill-posed inverse problem and lies beyond the scope of this work, non-static screening masses at Matsubara frequencies $\omega_n = 2\pi n T$ ($n=1,2,\dots$) encode information about the same medium interactions that shape the spectral function at finite frequency \cite{Brandt:2014uda,Ce:2023oak}.
As such, they provide complementary, model-independent information on the dynamics of the QGP that can inform and benchmark spectral reconstructions.
Furthermore, non-static masses test whether contributions beyond the known perturbative ones are relevant to explain the dynamics of the quark-gluon plasma in the non-static sectors up to temperatures of the order of the electroweak scale.

Computing non-static correlators is significantly more challenging than computing static ones due to a severe signal-to-noise ratio (SNR) problem \cite{Parisi:1983ae}.
As the Matsubara frequency increases, the screening mass becomes larger, leading to an exponential depletion of the signal relative to the variance, which remains dominated by the lightest static state.
To solve this problem, a multi-level integration technique in the presence of fermions is being actively developed~\cite{Ce:2016idq,Ce:2016ajy,DallaBrida:2020cik}.
In our case, however, we found that the gain due to the volume averaging obtained by using random sources~\cite{Dong:1993pk, Michael:1998sg} is sufficient to have a clean signal for the correlators we are interested in.
In particular, this is also true for the vector and axial correlators for which the random-source estimators are not efficient at zero temperature.

The paper is organized as follows.
In Section~\ref{sec:theory} we define the non-static mesonic correlation functions, the corresponding screening masses, and we introduce the shifted boundary conditions \cite{Giusti:2011kt,Giusti:2010bb,Giusti:2012yj} which are imposed on the simulated lattices.
Section~\ref{sec:estimators} describes the numerical estimators of the correlators, including the random sources, and Section~\ref{sec:lattice} summarizes the lattice setup.
The analysis of the effective masses is discussed in Section~\ref{sec:effmass}, and the continuum-limit extrapolations in Section~\ref{sec:results}.
In Section~\ref{sec:conclusion} we interpret our results, comparing them with the next-to-leading order perturbative predictions \cite{Laine:2003bd,Brandt:2014uda,Ce:2025ihd} and discussing the implications for the high-temperature phase of QCD.
The appendices collect technical material and data: the Ward-Takahashi identities relating the different channels (Appendix~\ref{app:WTIs}), the perturbative results (Appendix~\ref{app:pert}), the screening masses in the free lattice theory (Appendix~\ref{app:free}), the Matsubara projection on lattices non-commensurate with the shift (Appendix~\ref{app:residual_phase}), the tables of the continuum-limit fits (Appendix~\ref{sec:cont_table}), and the raw lattice data (Appendix~\ref{sec:raw_data}).

\section{Preliminaries}\label{sec:theory}

We investigate correlators of flavor non-singlet mesonic fields in QCD with $\Nf=3$ flavors of massless quarks defined as
\begin{equation}\label{eq:meson_generic}
    \genericOp^a(x)=\overline{\psi}(x)\Gamma_{\genericOp} T^a\psi(x)\, ,
\end{equation}
where $T^a$, $a= 1,\ldots, (\Nf^2-1)$, are the generators of $\mathrm{SU}(\Nf)$ normalized to $2\Tr(T^a T^b)=\delta^{ab}$\,.
The matrix $\Gamma_{\genericOp}=\{\mathds{1},\gamma_5,\gamma_{\mu},\gamma_{\mu}\gamma_5\}$ specifies the structure of the bilinear operator in Dirac space, corresponding, respectively, to the labeling $\genericOp=(S, P, V_\mu,A_\mu$).
The fields are SU(3) color singlets and the corresponding indices are suppressed.
We focus on two-point correlation functions measured along the spatial direction $x_3$, projected to a definite Matsubara frequency $\omega_n=2n\pi T$, and to zero momentum in the transverse directions $\bs{x}_\transverse\equiv(x_1,x_2)$
\begin{equation}\label{eq:twopoint_generic}
    C^{(n)}_{\genericOp}(x_3)=\int \diff x_0\ \e{\I\omega_n x_0}\int \diff\bs{x}_\transverse \la \genericOp^a(x)\genericOp^a(0)\ra\,.
\end{equation}
No summation is intended over $a$.
However, the two-point function is independent of $a$ since quark flavors are degenerate and, thus, the index is dropped on the l.h.s.
After integrating over the fermionic fields, the only contribution comes from the Wick connected contraction
\begin{equation}\label{eq:twopoint_conn}
    \la \genericOp^a(x)\genericOp^a(0)\ra = -\dfrac{1}{2}\la \Tr{\Gamma_{\genericOp} S(x,0) \Gamma_{\genericOp} S(0,x)}\ra\,,
\end{equation}
where $S(x,0)$ is the quark propagator from the origin to the point $x$.
Note that the expectation value on the r.h.s.\ is computed only by integrating over the gauge field, but we do not introduce a different symbol since this ambiguity is easily resolved from the context.

Screening masses are defined as
\begin{equation}\label{eq:scm_def}
    m_{\genericOp}^{(n)}\equiv -\lim_{x_3\rightarrow\infty}\der{x_3}\ln C_{\genericOp}^{(n)}(x_3)\, .
\end{equation}
They characterize the exponential decay of the correlators at large distances, and they are specific to the field $\genericOp$ and the Matsubara sector $n$.

\subsection{Shifted boundary conditions}\label{sec:sbc}

Thermal QCD can be formulated in a moving reference frame by setting shifted boundary conditions on the fields~\cite{Giusti:2011kt,Giusti:2010bb,Giusti:2012yj}
\begin{equation}\label{eq:sbc}
\begin{aligned}
  U_\mu(x_0+L_0,\bs{x})       &= U_\mu(x_0,\bs{x}-L_0\bs{\xi})\,,\\[0.125cm]
  \psi(x_0+L_0,\bs{x})        &= -\psi(x_0,\bs{x}-L_0\bs{\xi})\, ,\\[0.125cm]
  \bar{\psi}(x_0+L_0,\bs{x})  &= -\bar{\psi}(x_0,\bs{x}-L_0\bs{\xi})\,,
\end{aligned}
\end{equation}
where $L_0$ is the size of the system along the compact direction and $\bs{\xi}$ is a three-dimensional vector that specifies the shift.
Along the other directions we choose periodic boundary conditions for all the fields.
A coordinate transformation relates the moving frame to the rest frame where thermal QCD is conventionally formulated.
Given our choice for the shift vector $\bs{\xi}=(\xi,0,0)$, the mapping between the two frames is
\begin{equation}\label{eq:lorentz_transf}
    \begin{cases}
        x_0'=\lp x_0+\xi x_1 \rp\gamma\\
        x_1'=\lp x_1-\xi x_0\rp\gamma\\
        x_2'=x_2\\
        x_3'=x_3
    \end{cases}
\end{equation}
where the primed variables denote the coordinates in the rest frame and $\gamma=1/\sqrt{1+\xi^2}$.
This transformation shows that setting shifted boundary conditions is equivalent to considering a system with standard (anti)periodic boundary conditions and temporal extension $L_0' = L_0/\gamma$.
The temperature of the thermal system is thus given by
\begin{equation}\label{eq:T_gamma}
    T=\frac{1}{L_0'}=\frac{\gamma}{L_0}\, .
\end{equation}
Matsubara frequencies for bosons are similarly rescaled by a factor $\gamma$ when expressed in terms of $L_0$
\begin{equation}\label{eq:matsubara_gamma}
    \omega_n =
    2n \pi T = 2n \frac{\pi\gamma}{L_0}\, . 
\end{equation}
The phase factor appearing in Eq.~\eqref{eq:twopoint_generic} is modified accordingly, and it becomes
\begin{equation}\label{eq:phase_prime}
    2n\, \dfrac{\pi}{L_0} x_0 \rightarrow 2n\, \frac{\pi}{L_0'} x_0'=2n\, \dfrac{\pi}{L_0} \gamma^2 ( x_0+\xi x_1 )\, .
\end{equation}

The change of coordinates given in Eq.~\eqref{eq:lorentz_transf} applies also to the vector field
\begin{equation}\label{eq:lorentz_transfV}
    \begin{cases}
        V_0'=\lp V_0+\xi V_1 \rp\gamma\\
        V_1'=\lp V_1-\xi V_0\rp\gamma\\
        V_2'=V_2\\
        V_3'=V_3
    \end{cases}
\end{equation}
yielding the following relations for the two-point correlation functions
\begin{gather}
    \begin{split}
        \langle V_0'(x)V_0'(0)\rangle
        &= \gamma^2\Big[ \langle V_0(x)V_0(0)\rangle + \xi^2 \langle V_1(x)V_1(0)\rangle \\
        &+ \xi\,  \Big( \langle V_0(x)V_1(0)\rangle + \langle V_1(x)V_0(0)\rangle \Big) \Big]\, ,
    \end{split}\label{eq:v00}\\[0.125cm]
    \begin{split}
        \langle V_1'(x)V_1'(0)\rangle
        &= \gamma^2\Big[ \langle V_1(x)V_1(0)\rangle + \xi^2 \langle V_0(x)V_0(0)\rangle  \\
        &- \xi\, \Big(\langle V_1(x)V_0(0)\rangle + \langle V_0(x)V_1(0)\rangle \Big)\Big]\, .
    \end{split}\label{eq:v11}
\end{gather}
The correlators of the other two components, $V_2$ and $V_3$, are unaffected.
In what follows, we drop the prime on $V_0'$ when referring to the rest-frame temporal correlator $C^{(n)}_{V_0'}(x_3)$.
For the transverse channel, we use the average
\begin{equation}
C^{(n)}_{\Vt}(x_3) = \frac{1}{2}\Big\{C^{(n)}_{V_1'}(x_3) + C^{(n)}_{V_2}(x_3)\Big\}\, . 
\end{equation}
Analogous relations and conventions hold for the axial-vector field.
We note that, although shifted boundary conditions are not strictly required for an efficient determination of screening masses, we employ them here to exploit the gauge field ensembles generated for other projects~\cite{DallaBrida:2021ddx,Giusti:2024ohu,Bresciani:2025vxw,Bresciani:2025mcu}.

\section{Numerical estimators of correlators}\label{sec:estimators}

In the presence of shifted boundary conditions, once the fermions have been integrated out and the field correlator replaced by the Wick contraction in Eq.~\eqref{eq:twopoint_conn}, Eq.~\eqref{eq:twopoint_generic} is discretized on the lattice as\footnote{We use the same notation as in the continuum since any ambiguity can be resolved from the context.}
\begin{equation}\label{eq:twopoint_lat}
    C^{(n)}_{\genericOp}(x_3) = -\frac{a^3}{2}\sum_{x_\transverse}\e{\I\phi_n(x_\transverse)}\la\Tr{\Gamma_{\genericOp} S(x,0)\Gamma_{\genericOp}  S(0,x)} \ra,
\end{equation}
where the phase $\phi_n(x)=2\pi n \gamma^2\lp x_0+\xi x_1\rp/L_0$ comes from Eq.~\eqref{eq:phase_prime}, and $x=(x_\transverse,x_3)$ with $x_\transverse=(x_0,\bs{x}_\transverse)$.

When $C^{(n)}_{\genericOp}(x_3)$ is computed by Monte Carlo simulations, its signal-to-noise ratio (SNR) at large $x_3$-distances goes as
\begin{equation}\label{eq:SNR}
    \frac{C_{\genericOp}^{(n)}(x_3)}{\sigma_{C_{\genericOp}^{(n)}}(x_3)} \stackrel{x_3\gg1}{\propto} \exp\lcb-\lp m^{(n)}_{\genericOp} -m_P^{(0)}\rp x_3\rcb ,
\end{equation}
where, as usual, with $\sigma^2_{C_{\genericOp}^{(n)}}(x_3)$ we indicate the variance of the correlator which can be written as
\begin{equation}\label{eq:varG}
\begin{split}
    \sigma^2_{C_{\genericOp}^{(n)}}(x_3) &= \frac{a^6}{4} \sum_{x_\transverse,y_\transverse}
    \e{\I\phi_n(x_\transverse-y_\transverse)} \\
    &\times \langle \genericOp_{rr'}(x) \genericOp_{ss'}(y) \genericOp_{r'r}(0) \genericOp_{s's}(0)  \rangle\,  
\end{split}
\end{equation}
for the bilinears that we consider.
At high temperature, quarks effectively behave as quasi-static modes with a thermal mass of the order of $\pi T$.
As a result, for $n=0$ the mass of the static mesons is close to $2\pi T$ \cite{DallaBrida:2021ddx}, and the degradation of the SNR is very mild allowing for a precise determination in all channels.
This differs from the zero-temperature case, where, due to the spontaneous breaking of chiral symmetry, the pseudoscalar meson is much lighter than the lightest states in the other channels.

As the Matsubara frequency increases the screening masses become larger, leading to a severe exponential depletion of the SNR in Eq.~\eqref{eq:SNR}.
On the one hand, multi-level integration would address this problem, but it requires substantial effort to implement and is still under development.
On the other hand, it turns out (see below) that at high temperature random-source estimators~\cite{Dong:1993pk, Michael:1998sg} are very efficient in all mesonic channels unlike at zero temperature~\cite{DallaBrida:2020cik,Giusti:2019kff}.
For our purposes, since we consider lattices with very large volumes, it is therefore sufficient to drastically increase the prefactor on the r.h.s.\ of Eq.~\eqref{eq:SNR} by a factor proportional to $\sqrt{L_0L^2}$ exploiting translation invariance and computing a (sub)volume-averaged correlator $\bar{C}_{\genericOp}^{(n)}(x_3)$.
As we will see, this can be easily achieved by introducing estimators employing a limited number of random sources.

\begin{figure}[t]
    \includegraphics[width=\columnwidth]{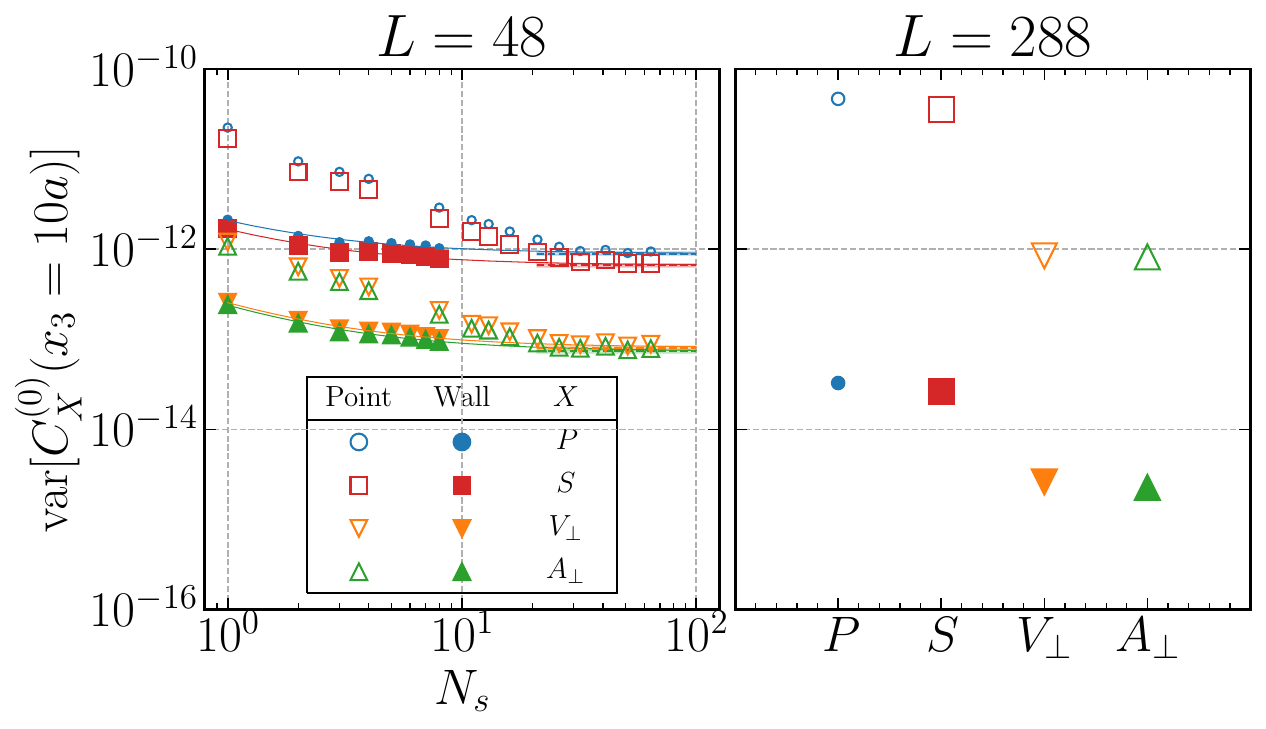}
    \caption{%
        Variance of static mesonic correlators at $x_3=10a$ on ensembles at $T_1=\qty{82.3}{\GeV}$.
        Left: variance vs.\ number of sources on a  $6\times 48^3$ lattice for point (empty symbols) and random wall (solid symbols) sources.
        Colored curves show fits to Eq.~\eqref{eq:var_total}, with a noise contribution proportional to $1/N_s$.
        Dashed lines show the fitted gauge variance as $N_s\to\infty$.
        Right: variance for a single point vs.\ single random source on a $6\times 288^3$ lattice in various channels.
    }
    \label{fig:pr_var_cmp}
\end{figure}

\subsection{Random wall sources}\label{sec:rndsrc}
To carry out the (sub)volume averaging, we introduce a set of random fields $\eta_i(y)$, $i=1,\ldots ,N_s$, defined on the $y_3$-slice identified by $\bar{y}_3$
\begin{equation}\label{eq:randsourceform}
\eta_i (y)=\delta_{y_3\overline{y}_3}\eta_i(y_\transverse,y_3)\, ,
\end{equation}
satisfying
\begin{equation}\label{eq:rsdef}
    \langle \eta_{i}(y_\transverse) \rangle = 0 , \quad \langle \eta_{i}(y_\transverse)\eta_{j}^*(z_\transverse) \rangle = \delta_{ij}\delta_{y_\transverse z_\transverse}\,  .
\end{equation}
We use $\mathrm{U}(1)$ noise $\eta_i$ that in addition satisfies $|\eta_{i}(y_\transverse)|^2=1$~\cite{Dong:1993pk}.
For a given background gauge field, a stochastic estimator of $\bar{C}_{\genericOp}^{(n)}$ is given by
\begin{equation}\label{eq:rscorr}
\begin{split}
    \mathcal{C}_{\genericOp}^{(n)}(x_3,\bar{y}_3) = -\dfrac{a^6}{2L_0L^2} \dfrac{1}{N_s}
  \sum_{i=1}^{N_s} \sum_{x_\transverse,y_\transverse,z_\transverse}\!\!\! \e{\I\phi_n(x_\transverse-y_\transverse)} \\
    {}\times \eta_{i}^*(y)\Gamma_{\genericOp} S(y,x)\Gamma_{\genericOp} S(x,z)\eta_{i}(z)\bigg\rvert_{z_3=y_3=\bar{y}_3} \, .
\end{split}
\end{equation}
It can be numerically evaluated by noticing that
\begin{equation}\label{eq:rsestimate}
\begin{split}
  \mathcal{C}_{\genericOp}^{(n)}(x_3,\bar{y}_3) ={}& -\frac{a^6}{2L_0L^2}\frac{1}{N_s}\sum_{i=1}^{N_s}\sum_{x_\transverse} \e{\I\phi_n(x_\transverse)} \\
  &\times \tilde{\varphi}^\dagger_i(x)\, \gamma_5\, \Gamma_{\genericOp}\,\varphi_i(x) \,,
\end{split}
\end{equation}
where the fields $\tilde{\varphi}_i(x)$ and $\varphi_i(x)$ are computed as
\begin{align}
    \varphi_i(x) &=\sum_{z_\transverse}S(x,z)\, \eta_i(z) 
    \bigg\rvert_{z_3=\bar{y}_3}, \label{eq:diraceq_stat} \\ 
    \tilde{\varphi}_i(x) &=\sum_{y_\transverse} \e{\I\phi_n(y_\transverse)} S(x,y)\gamma_5 \Gamma_\genericOp^\dagger \eta_i(y)\bigg \rvert_{y_3=\bar{y}_3}. \label{eq:diraceq_nonstat}
\end{align}
The variance of the estimator in Eq.~\eqref{eq:rscorr} is a sum of two terms
\begin{equation}\label{eq:var_total}
\sigma^2_{\mathcal{C}_{\genericOp}^{(n)}} = \sigma^2_{\overline C_{\genericOp}^{(n)}} +
\sigma^2_{\mathcal{C}_{\genericOp}^{(n)}\!\!,\mathrm{rnd}}\, ,
\end{equation}
the gauge variance analogous to the one in Eq.~\eqref{eq:varG} but for the correlator averaged over the $L_0L^2/a^3$ points
\begin{equation}\label{eq:varGV}
\begin{split}
    &\sigma^2_{\overline C_{\genericOp}^{(n)}}(x_3) = \frac{a^9}{4L_0L^2} \sum_{x_\transverse,y_\transverse,z_\transverse} \e{\I\phi_n (x_\transverse-y_\transverse+z_\transverse)} \\
    &\times \langle \genericOp_{rr'}(x) \genericOp_{ss'}(0_\transverse,x_3) \genericOp_{r'r}(y) \genericOp_{s's}(z)  \rangle \bigg\rvert_{z_3=y_3=\bar{y}_3} \,
\end{split}
\end{equation}
and the additional contribution from the random {\it noise} which can be rewritten as
\begin{equation}\label{eq:sigextra}
\begin{split}
    &\sigma^2_{\mathcal{C}_{\genericOp}^{(n)}\!\!,\mathrm{rnd}}(x_3) = \epsilon_{\genericOp} \frac{a^9}{4L_0L^2} \frac{1}{N_s} \sum\limits_{x_\transverse,y_\transverse,z_\transverse} \e{\I\phi_n(x_\transverse)} \\
    &\times \la \genericOp_{rr'}(x) P_{r's'}(z) \genericOp_{s's}(0_\transverse,x_3) P_{sr}(y)\ra \bigg\rvert_{z_3=y_3=\bar{y}_3}\, ,
\end{split}
\end{equation}
where the indices $r,r',s,s'$ label different (quenched) flavors with the same mass, and $\epsilon_{\genericOp}=+1$ for $\genericOp=V_\mu$ or $\epsilon_{\genericOp}=-1$ for $\genericOp=S,P,A_\mu$.
\begin{figure}[t]
    \includegraphics[width=\columnwidth]{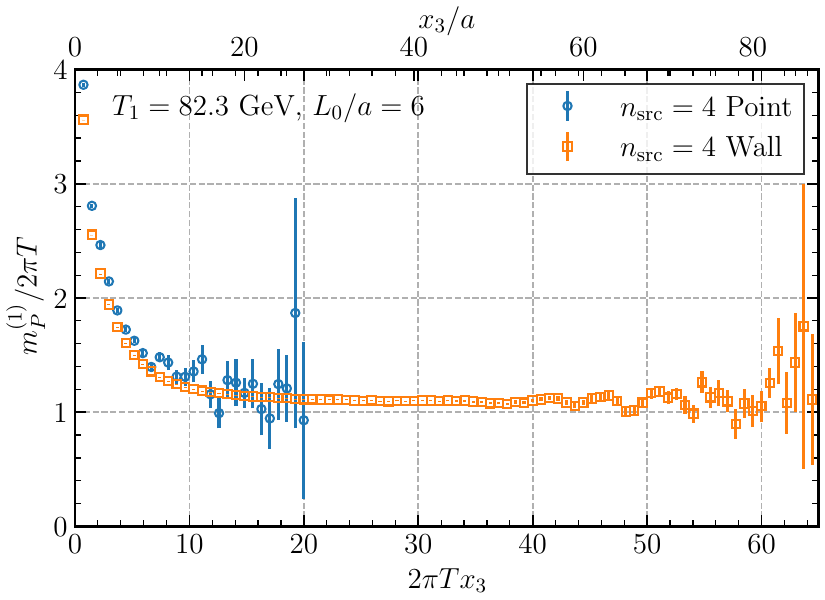}
    \caption{%
        Effective mass for the $n=1$ pseudoscalar channel extracted from a correlator computed with 4 point sources (blue circles) and with 4 random sources (orange squares), at temperature $T_1=\qty{82.3}{\GeV}$ on a $6\times 288^3$ lattice.
    }
    \label{fig:scm_pr_cmp}
\end{figure}

To assess the efficiency of the random-source estimators in Eq.~\eqref{eq:rsestimate}, in the left panel of Fig.~\ref{fig:pr_var_cmp} we show the variance of static meson correlators at distance $x_3=10\, a$ on a $6\times 48^3$ lattice as a function of the number of $\mathrm{U}(1)$ random sources (solid symbols).
A few random sources are enough for the total variance to approach the gauge variance for all channels.
This indicates that, for a single source, the additional contribution in Eq.~\eqref{eq:sigextra} is comparable to the gauge variance in Eq.~\eqref{eq:varGV}.
This differs from the zero-temperature case, where the noise variance for a single random source is orders of magnitude larger than the gauge variance, especially for the vector and axial correlators.

In the same panel of Fig.~\ref{fig:pr_var_cmp} we also show the analogous results obtained with point sources as a function of the number of them (empty symbols).
The comparison reveals that, already in this small volume, the use of random sources yields a reduction of approximately one order of magnitude in the variance compared to the point sources.
The gain becomes more than two orders of magnitude in a larger $6\times 288^3$ lattice as displayed in the right panel of Fig.~\ref{fig:pr_var_cmp}, consistent with the expected $1/(L_0L^2)$ scaling of the variance.

The effect of using the estimator in Eq.~\eqref{eq:rsestimate} on the determination of the screening masses can be appreciated in Fig.~\ref{fig:scm_pr_cmp} which compares the effective mass for the $n=1$ pseudoscalar channel computed with 4 point sources and with 4 $\mathrm{U}(1)$ random sources at $T_1=\qty{82.3}{\GeV}$ on a $6\times 288^3$ lattice.

These results highlight that in the high-temperature regime random sources provide a very effective strategy to compute two-point bilinear correlators.
In the rest of the paper we use these estimators to compute mesonic screening masses.

\section{The lattice setup}\label{sec:lattice}

\begin{wraptable}[18]{r}{2.7cm} 
    \vspace{-\intextsep}\vspace{-\baselineskip}
    \caption{Values of $T$ used in the simulations.}
    \label{tab:T}
    \centering
    \begin{tabular}%
        {cS[table-format=3.3(2)]}
    \midrule\midrule
             & {$T$ (\unit{\GeV})} \\
    \midrule
    $T_0$    & 164.6(5.6)  \\
    $T_1$    &  82.3(2.8)  \\
    $T_2$    &  51.4(1.7)  \\
    $T_3$    &  32.8(1.0)  \\
    $T_4$    &  20.63(63)  \\
    $T_5$    &  12.77(37)  \\
    $T_6$    &   8.03(22)  \\
    $T_7$    &   4.91(13)  \\
    $T_8$    &   3.040(78) \\
    $T_9$    &   2.833(68) \\
    $T_{10}$ &   1.821(39) \\
    $T_{11}$ &   1.167(23) \\
    \midrule\midrule
    \end{tabular}
\end{wraptable}

We consider four-dimensional lattices with size $L_0$ in the compact (temporal) direction and extension $L$ along the three spatial directions that were generated in Ref.~\cite{DallaBrida:2021ddx}.
The shift vector is set to $\bs{\xi}=(1,0,0)$ so that $\gamma=1/\sqrt{2}$.
The values of the twelve temperatures considered, $T_0,\ldots, T_{11}$, are reported in Table~\ref{tab:T}, spanning the range from \qty{1}{\GeV} to \qty{165}{\GeV}.
The Wilson gauge action~\cite{Wilson:1974sk} is used for $T_0,\ldots, T_8$, and the tree-level improved Lüscher-Weisz gauge  action~\cite{Luscher:1984xn} for the three lowest temperatures, $T_9$, $T_{10}$, and $T_{11}$.
The O($a$)-improved Dirac operator~\cite{Sheikholeslami:1985ij} is always employed for the fermionic sector of the lattice QCD action.

Four values of the lattice spacing $a$, corresponding to $L_0/a=4$, 6, 8, and 10, are considered for $T_1,\ldots, T_8$.
At the three lowest temperatures, the finest lattice spacing, $L_0/a=10$, is not simulated, while at the highest temperature only $L_0/a = 4$ and $6$ are considered.
The bare coupling and the critical mass $m_{\rm cr}$ are fixed at each lattice spacing by adopting the strategy explained in detail in appendix B of Ref.~\cite{DallaBrida:2021ddx}.
The lattice size in the spatial directions is as large as $L/a=288$---corresponding to values for $L T$ between 20 and 50---so as to ensure that finite size effects remain negligible with respect to the statistical accuracy of the numerical results.
We have explicitly verified this point for the masses considered in this paper by dedicated checks analogous to those described in Section 5 of Ref.~\cite{DallaBrida:2021ddx}.
For all other details and unexplained notation see Ref.~\cite{DallaBrida:2021ddx}.

\section{Effective mass strategy and results}\label{sec:effmass}

\begin{figure}[t]
    \includegraphics[width=\columnwidth]{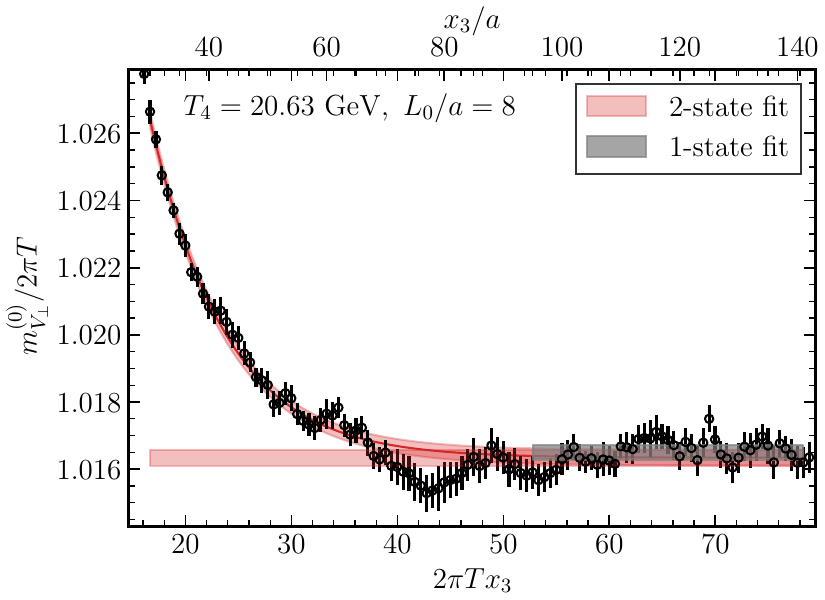}
    \caption{%
        Effective screening mass for the $n=0$ $\Vt$ channel ($8\times 288^3$ lattice,  $T_4=\qty{20.63}{\GeV}$).
        The red curve is a two-state fit with the horizontal red band representing the ground-state screening mass.
        The gray band indicates the weighted average in the plateau region, used as the final mass estimate.
        All fits are shown over the ranges determined in the text.
    }
    \label{fig:effmass_P_w0}
\end{figure}

The screening masses are extracted from the volume-averaged correlators as weighted averages over suitably identified plateau regions of the cosh-effective mass.
The plateau is determined through a two-state fit to the effective mass data: the endpoint is fixed as the last point with a relative error below 12.5\%, while the starting point is selected by minimizing the uncorrelated $\chi^2/\mathrm{d.o.f.}$ and requiring the stability of the fit parameters under small variations.
This procedure provides a controlled estimate of the contamination due to the first excited state and allows for a quantitative identification of the onset of the plateau.

For the $P$ and $\Vt$ channels in the $n=0$ sector, the SNR degrades little, so the plateau extends nearly to the midpoint of the lattice.
This gives sub-permille precision on the screening masses, an improvement of about one order of magnitude over Ref.~\cite{DallaBrida:2021ddx}.
The splitting between $\Vt$ and $P$ is determined with a relative error of around \qty{1}{\percent}, typically improving by a factor of five or more compared with Ref.~\cite{DallaBrida:2021ddx}.
Figure~\ref{fig:effmass_P_w0} shows a representative effective mass and the corresponding fits.
The full set of results is reported in the Appendix in Tables~\ref{tab:raw_data_n0}--\ref{tab:raw_data_n2}.
We have also measured the screening masses in the ``chiral partners'' $S$ and $A_\transverse$ channels.
The Abelian and non-Abelian axial WTIs, in the absence of anomalous and spontaneous symmetry breaking, predict degeneracy between the scalar and the pseudoscalar, and between the vector and the axial-vector up to discretization errors, see Appendix~\ref{app:WTIs}.
The differences $m^{(0)}_S-m^{(0)}_P$ and $m^{(0)}_{A_\transverse}-m^{(0)}_{\Vt}$ turn out to be non-zero at finite lattice spacing but, as discussed in Appendix~\ref{app:WTIs}, extrapolate to zero in the continuum limit with sub-permille precision even at the lowest temperature, confirming the restoration of chiral symmetry to very high accuracy.

\begin{figure}[t]
    \includegraphics[width=\columnwidth]{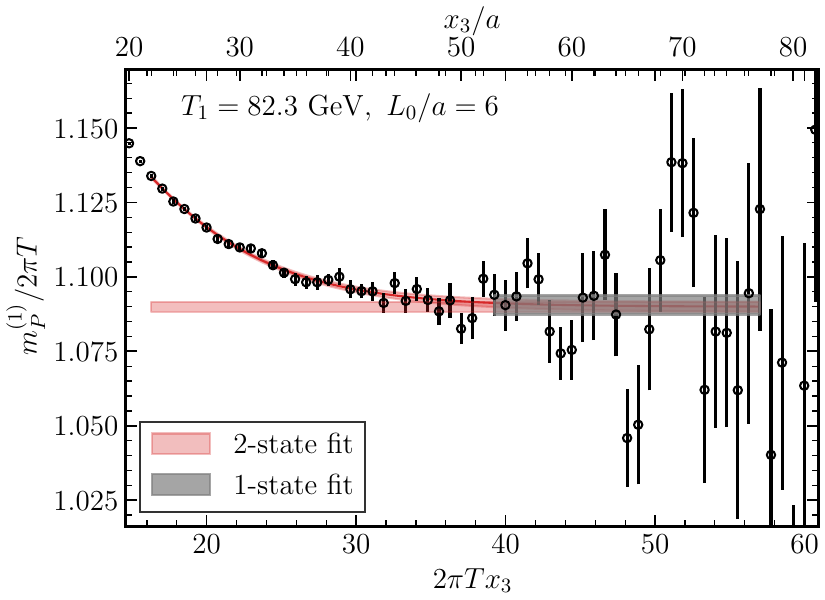}
    \caption{%
        Effective screening mass for the $n=1$ pseudoscalar channel ($6\times 288^3$ lattice,  $T_1=\qty{82.3}{\GeV}$).
        The red curve is a two-state fit with the horizontal red band representing the ground-state screening mass.
        The gray band indicates the weighted average in the plateau region, used as the final mass estimate.
        All fits are shown over the ranges determined in the text.
    }
    \label{fig:effmass_P_w1}
\end{figure}

The determinations of $m^{(0)}_{V_0}$ and of all masses in the $n=1$ sector are affected by an SNR problem, resulting in comparatively shorter plateaus and less precise screening masses.
The precision is at the percent level or better, with the exception of $m^{(1)}_{V_0}$, which is lighter than $m^{(0)}_{V_0}$ (except at the coarsest $L_0/a=4$) and is determined with per-mille precision.
Owing to the larger statistical errors, the difference $m^{(0)}_{A_0}-m^{(0)}_{V_0}$ turns out to be compatible with zero already at finite lattice spacing.
The same holds in the $n=1$ sector for the differences $m^{(1)}_S-m^{(1)}_P$, $m^{(1)}_{A_\transverse}-m^{(1)}_{\Vt}$ and $m^{(1)}_{A_0}-m^{(1)}_{V_0}$, as well as $m^{(1)}_{V_0}-m^{(1)}_{V_3}$ and $m^{(1)}_{A_0}-m^{(1)}_{A_3}$, see the discussion in Appendix~\ref{app:WTIs}.
Moreover, the $P$ and $\Vt$ masses in the $n=1$ sector are in general compatible within uncertainties, albeit with significantly larger statistical errors with respect to the $n=0$ case, in contrast to the spin splitting observed in the static sector.
A representative example of effective mass and its fits for the $n=1$ case is shown in Fig.~\ref{fig:effmass_P_w1}, while the full set of results is reported in Table~\ref{tab:raw_data_n1}.

\begin{figure}[t]
    \includegraphics[width=\columnwidth]{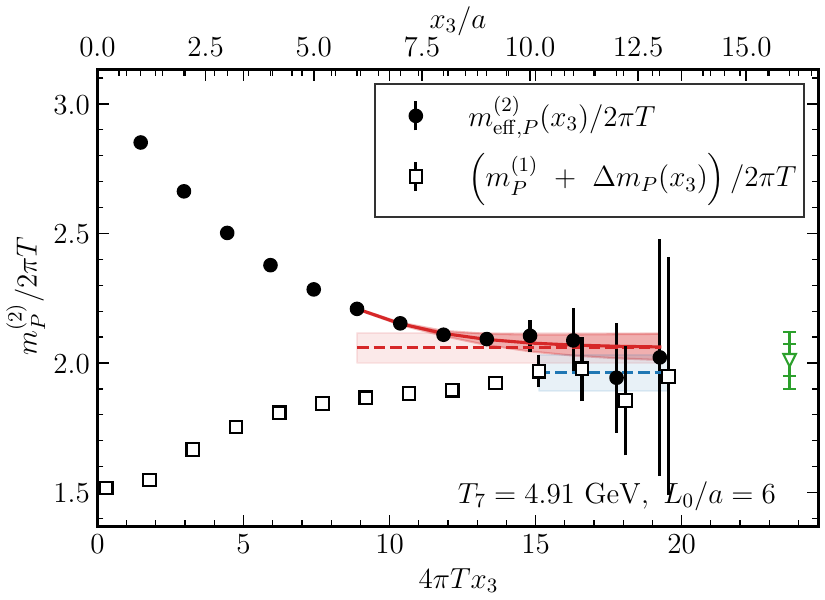}
    \caption{%
        Effective screening mass for the $n=2$ pseudoscalar channel (black points) compared to the sum of the $n=1$ screening mass and the effective mass difference (white squares).
        The red curve is a two-state fit with the horizontal red band representing the ground-state screening mass, while the blue band is a weighted average of the data extracted from the correlator ratio.
        The green triangle represents the final mass estimate obtained as described in the main text.
        The data refer to a $6\times 288^3$ lattice at temperature $T_7=\qty{4.91}{\GeV}$.
        \label{fig:effmass_P_w2}
    }
\end{figure}

The correlators in the $n=2$ Matsubara sector are affected by a significantly more severe exponential decay of the SNR, as their long-distance behavior is dictated by a screening mass of order $4\pi T$.
This results in a limited spatial range for the effective mass analysis ($\sim 20$ $x_3$-slices or fewer), which makes the identification of a plateau less straightforward.
To extract the screening mass, we employ two strategies.
First, we perform a two-state exponential fit to the correlator data in a range chosen as described above (with the only difference being that we now choose the final point as the last available point with SNR greater than 1).
Second, in order to reduce the contamination of excited states in the effective mass, we extract the effective mass difference between the $n=2$ and $n=1$ sectors $\Delta m_{\genericOp}(x_3)=m^{(2)}_{\genericOp}(x_3)-m^{(1)}_{\genericOp}(x_3)$ from the correlator ratio in the respective sectors, and add it to the previously determined masses in the $n=1$ sector.
At large distances this observable coincides by construction with the effective mass in the $n=2$ sector, but we empirically observe a reduction in the excited-state contribution at short distances, which allows us to estimate the screening mass with a weighted average of the last few values before the signal is lost.
Our final estimate for the screening mass is given by an unweighted average of the two determinations above; to account for the fact that the two-state fit estimate lies systematically higher than the plateau average, we linearly add half the spread between the central values to the statistical error as a systematic uncertainty.
We finally achieve a $\approx\qty{10}{\percent}$ precision.
In the $n=2$ sector the differences $m^{(2)}_S-m^{(2)}_P$ and $m^{(2)}_{A_\transverse}-m^{(2)}_{\Vt}$ as well as $m^{(2)}_{V_0}-m^{(2)}_{V_3}$, $m^{(2)}_{A_0}-m^{(2)}_{A_3}$ and $m^{(2)}_{A_0}-m^{(2)}_{V_0}$ turn out to be compatible with zero within the statistical errors.
Moreover, the $P$ and $\Vt$ screening masses are in general compatible within the large uncertainties.
A representative example of effective mass and its fits for the $n=2$ case is shown in Fig.~\ref{fig:effmass_P_w2}, while the full set of results is reported in the Appendix in Table~\ref{tab:raw_data_n2}.

Since our results are consistent with the restoration of chiral symmetry at high temperatures, in the rest of this paper we focus on the masses in the $P$, $\Vt$ and $V_0$ channels only.

\section{Continuum-limit results}\label{sec:results}


After determining the screening masses across all temperatures and lattice spacings, we extrapolate to the continuum limit.
In order to reduce discretization errors and ensure a smoother extrapolation, we apply a tree-level improvement.
This is achieved by correcting the lattice data of the screening masses for the difference between the free-theory screening mass on the lattice, $m^{(n)}_{\mathrm{free}}(a)$ which is independent of the mesonic channel, and its corresponding continuum value, see Table~\ref{tab:tree_level_improvement} in Appendix~\ref{app:free}.
Specifically, we then define the improved screening masses as
\begin{equation}\label{eq:mes_tli}
    \bar{m}^{(n)}_{\genericOp}(a) = m^{(n)}_{\genericOp}(a) - \left( m^{(n)}_{\mathrm{free}}(a) - m^{(n)}_{\mathrm{free}}(0) \right) ,
\end{equation}
where $\genericOp=\{P,\Vt,V_0\}$.
These improved quantities are the primary data for the continuum limit extrapolations discussed in the following.

\begin{figure}[t]
    \includegraphics[width=\columnwidth]{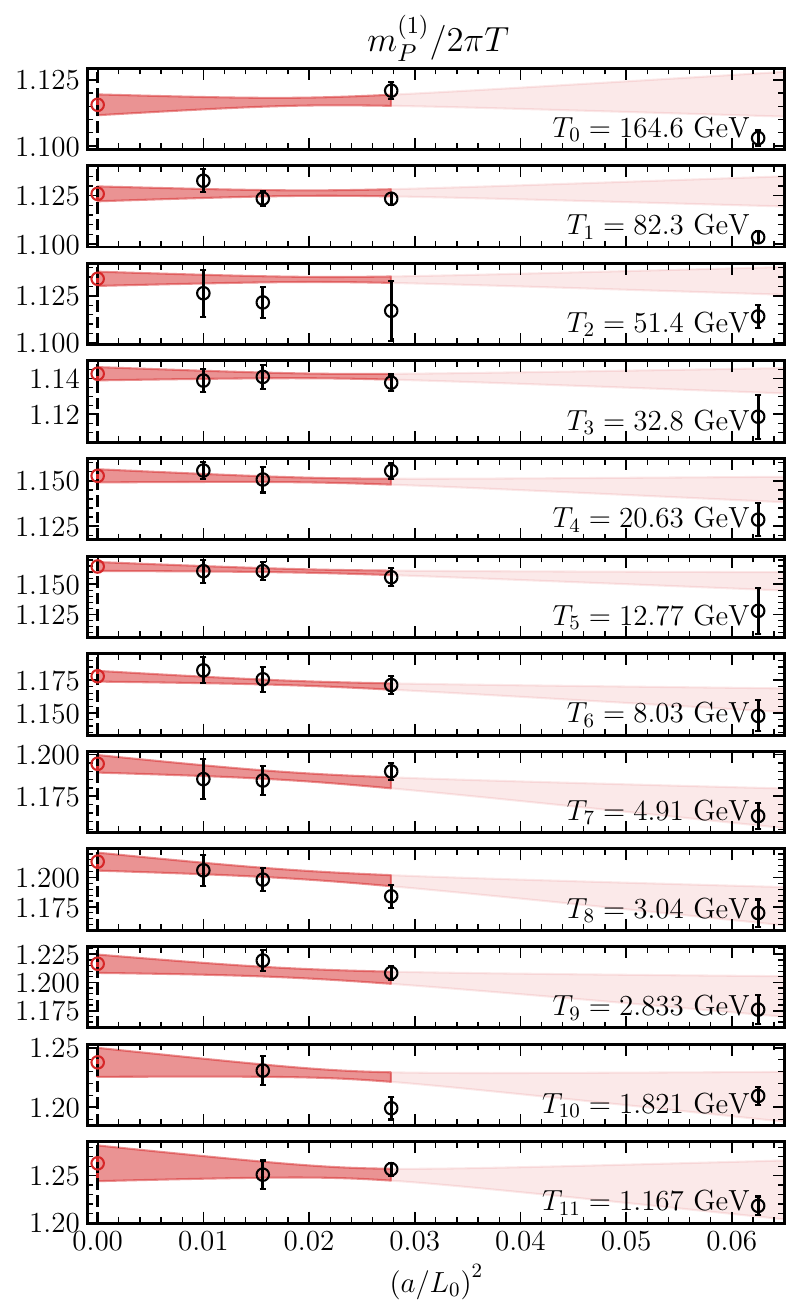}
    \caption{%
        Combined global fit of the tree-level improved pseudoscalar screening mass in the $n=1$ sector as described in the main text (fit \textsc{cut}).
    }
    \label{fig:cont_temp_plot_Pw1}
\end{figure}

As discussed in the previous section, the statistical precision of our results depends on sector and channel, reflecting the varying severity of the SNR problem.
In the most precise cases, discretization effects are sizable with respect to the (small) statistical errors, and cannot be adequately described by leading $(a/L_0)^2$ corrections alone when $L_0/a=4$ data are considered.
Thus, independent continuum extrapolations at fixed temperature lead to large errors in the continuum limit.
These fits, however, do not exploit the full potential of the data set.
Therefore, we perform a combined global fit in both temperature and lattice spacing.
Following the methodology of Refs.~\cite{DallaBrida:2021ddx,Giusti:2024ohu}, we study the temperature dependence in terms of $\hat{g}(T)$, the 5-loop $\overline{\mathrm{MS}}$ coupling renormalized at a scale $\mu=2\pi T$ obtained by numerically integrating the beta function computed at 5 loops~\cite{Herzog:2017ohr,Baikov:2016tgj} whose leading order expression is
\begin{equation}\label{eq:gmu}
  \frac{1}{\hat g^2(\mu)} = \frac{9}{8\pi^2} \ln  \frac{\mu}{\Lambda_{\MSbar}} +\ldots \, , \quad \mu=2\pi T\,,
\end{equation}
where $\Lambda_{\MSbar}=\qty{341}{\MeV}$ is taken from Ref.~\cite{Bruno:2017gxd}.
 
For each channel and sector we fit the Monte Carlo data with variations of the following ansatz
\begin{equation}\label{eq:fullfit}
\begin{multlined}
    \dfrac{\bar{m}^{(n)}_{\genericOp}}{2\pi T} = \left( b_0 + b_2\, \hat{g}^2(T) + b_3\, \hat{g}^3(T) + b_4\, \hat{g}^4(T)\right) \\
                                               + \left(\dfrac{a}{L_0}\right)^2\!\!\! \left(d_{2,2}^\mathrm{X}\, \hat{g}^2(T) + d_{2,3}^\mathrm{X}\, \hat{g}^3(T)\right)
                                               + d_{3,2}^\mathrm{X} \left(\dfrac{a}{L_0}\right)^3\!\!\! \hat{g}^2(T) .
\end{multlined}
\end{equation}

The first line represents the parametrization of the screening mass in the continuum.
Both the tree-level $b_0=\max(1, n)$ and the 1-loop $b_2$ contributions are set to their perturbative values~\cite{Laine:2003bd,Brandt:2014uda}, while higher-order coefficients, $b_3$ and $b_4$, are fit parameters.
The second line parametrizes discretization effects.
The discretization coefficients carry the label $\mathrm{X}=\mathrm{W},\mathrm{LW}$ because the data at temperatures $T_0$ through $T_8$ use the Wilson plaquette action, while those at $T_9$ through $T_{11}$ use the Lüscher-Weisz action.

\begin{table}[t]
    \caption{%
        Parameters of the $\hat{g}(T)$ dependency of the continuum-limit extrapolation according to Eq.~\eqref{eq:fullfit}.
        $b_2$ is fixed from the perturbative computation, while $b_3$ and $b_4$ are the result of the fits discussed in Section~\ref{sec:results}.
    }
    \label{tab:continuum_fit_parameters}
    \centering
    \begin{ruledtabular}
    \begin{tabular}{ccS[table-format=1.6{$\dots$}]S[table-format=1.4(2)]S[table-format=+1.4(2)]S[table-format=+1.4]}
            &  & {$b_2$} & {$b_3$} & {$b_4$} & {$\textrm{corr}(b_3,b_4)$} \\
        \midrule
        \multirow{3}{*}{$n=0$}%
            & $P$   & {\multirow{2}{*}{\num{0.032739}\dots}}%
                                    & 0.009(3) & -0.0209(23)  & -0.9945 \\
            & $\Vt$ &               & 0.005(3) & -0.0107(22) & -0.9936 \\
            & $V_0$ & 0.071877\dots & 0.059(16) & -0.028(13) & -0.9942 \\
        \midrule
        \multirow{3}{*}{$n=1$}%
            & $P$   & {\multirow{2}{*}{\num{0.074840}\dots}}%
                                    & 0.083(19) & -0.037(16) & -0.9931 \\
            & $\Vt$ &               & 0.11(3) & -0.049(22) & -0.9936 \\
            & $V_0$ & 0.053347\dots & 0.0301(25) & -0.0200(21) & -0.9940 \\
        \midrule
        \multirow{3}{*}{$n=2$}%
            & $P$   & {\multirow{2}{*}{\num{0.06315}\dots}}%
                                    & 0.66(23) & -0.39(19) & -0.9943 \\
            & $\Vt$ &               & 1.00(24)  & -0.65(19)  & -0.9938 \\
            & $V_0$ & \num{0.04327}\dots & 0.34(8) & -0.21(6) & -0.9947
    \end{tabular}
    \end{ruledtabular}
\end{table}

The complete fit to Eq.~\eqref{eq:fullfit} has $2+2\times3=8$ parameters and 43 data points, resulting in 35 degrees of freedom.
We refer to these fits as \textsc{full}.
While capturing the data trends, it typically yields large $\chi^2/\mathrm{d.o.f.}$ for the $P$ and $V_\perp$ channels in the static sector and for the $V_0$ channel in the $n=1$ sector, driven by the very precise and strongly artifact-affected $L_0/a=4$ data at high temperatures.
To address the observed discretization effects, we adopt a modified fitting strategy for these sectors.
We exclude the coarsest $L_0/a=4$ data, using the \textsc{full} fit to estimate $\ordersymbol((a/L_0)^3)$ effects.
Specifically, from the \textsc{full} fit we define systematic shifts
\begin{equation}\label{eq:systematic_shift}
    \Delta^{\mathrm{X}} = d_{3,2}^{\mathrm{X}}\,\hat{g}^2(T)\left(\frac{a}{L_0}\right)^3 ,
\end{equation}
which we combine in quadrature with the statistical errors of the finer lattices at the various temperatures.
We then repeat the combined global fit using the reduced ansatz that omits $d_{3,2}^\mathrm{W}$ and $d_{3,2}^\mathrm{LW}$, the terms proportional to $a^3$ discretization effects.
This model has 6 parameters for 31 points, corresponding to 25 degrees of freedom, and $\chi^2/\mathrm{d.o.f.}$ ranging from 0.77 to 1.15.
The resulting fit provides a stable continuum extrapolation of the lattice data and a precise parametrization of the temperature dependence of the screening masses in the continuum.
The values of the parameters for these fits are given in Tables~\ref{tab:cont_temp_PVTV0w0} and \ref{tab:cont_temp_PVTV0w1} in Appendix~\ref{sec:cont_table}, where the fit strategy is labeled as \textsc{mod}.

The remaining channels, namely the $V_0$ channel in the $n=0$ sector, $P$ and $V_\perp$ channels in the $n=1$ sector, and all masses in the $n=2$ sector, are affected by a more severe SNR problem, resulting in larger statistical errors.
Owing to this, a combined fit with the full ansatz of Eq.~\eqref{eq:fullfit} (\textsc{full}) yields a result with a good quality of fit, and the fitted coefficients of $\ordersymbol(a^3)$ subleading lattice artifacts are statistically significant.
However, we note that in these cases a combined linear extrapolation in $a^2$ (i.e.\ setting $d_{3,2}^X=0$ in Eq.~\eqref{eq:fullfit}) also results in a good fit quality, the only exception being the $V_0$ channel in the $n=0$ sector for which a linear fit is poor.
To reduce sensitivity to the parametrization of higher-order discretization effects, also for these channels we choose to discard the $L_0/a=4$ data points and extrapolate the remaining finer ensembles linearly in $a^2$.
However, owing to the larger statistical errors, we do not include the systematic shifts of Eq.~\eqref{eq:systematic_shift}.
These fits yield $\chi^2/\mathrm{d.o.f.}$ values between 0.20 and 1.06 and provide our preferred continuum extrapolations for these channels.
The values of the parameters of these fits, with the strategy labeled \textsc{cut}, are reported in Tables~\ref{tab:cont_temp_PVTV0w0}, \ref{tab:cont_temp_PVTV0w1} and \ref{tab:cont_temp_PVTV0w2} in Appendix~\ref{sec:cont_table}.

The continuum-limit results at any temperature are obtained from Eq.~\eqref{eq:fullfit} setting all $d_{i,j}^\mathrm{X}=0$ and the $b_i$ parameters to the values in Table~\ref{tab:continuum_fit_parameters}.
As a representative example, in Fig.~\ref{fig:cont_temp_plot_Pw1} we show the combined fit for the pseudoscalar screening mass in the $n=1$ sector.

\subsection{Spin-splitting}

\begin{figure*}[t]
    \includegraphics[width=\columnwidth]{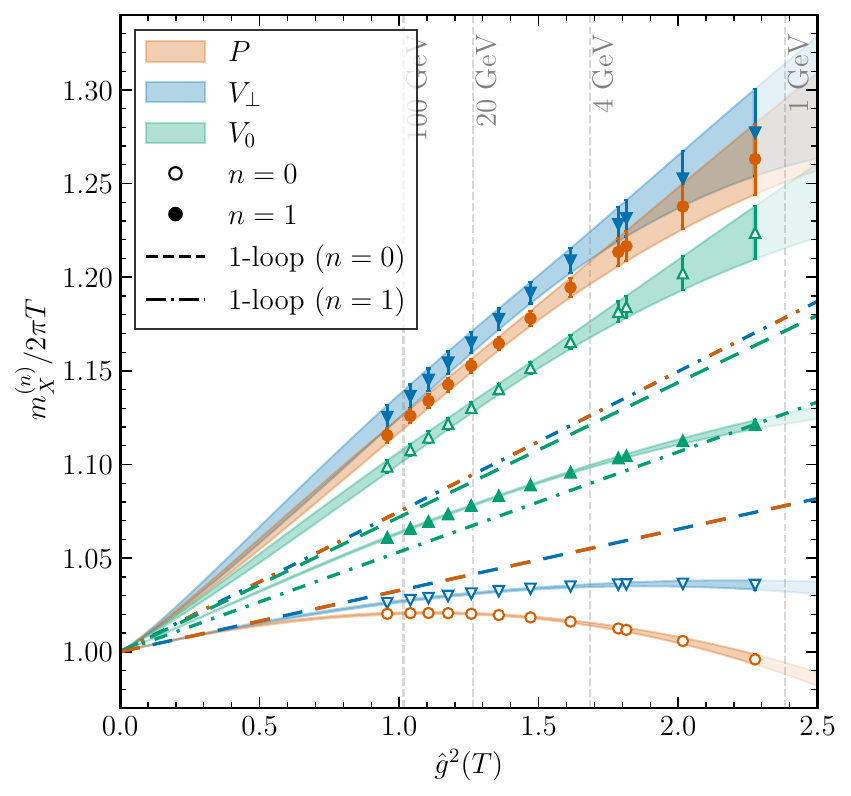}%
    \includegraphics[width=\columnwidth]{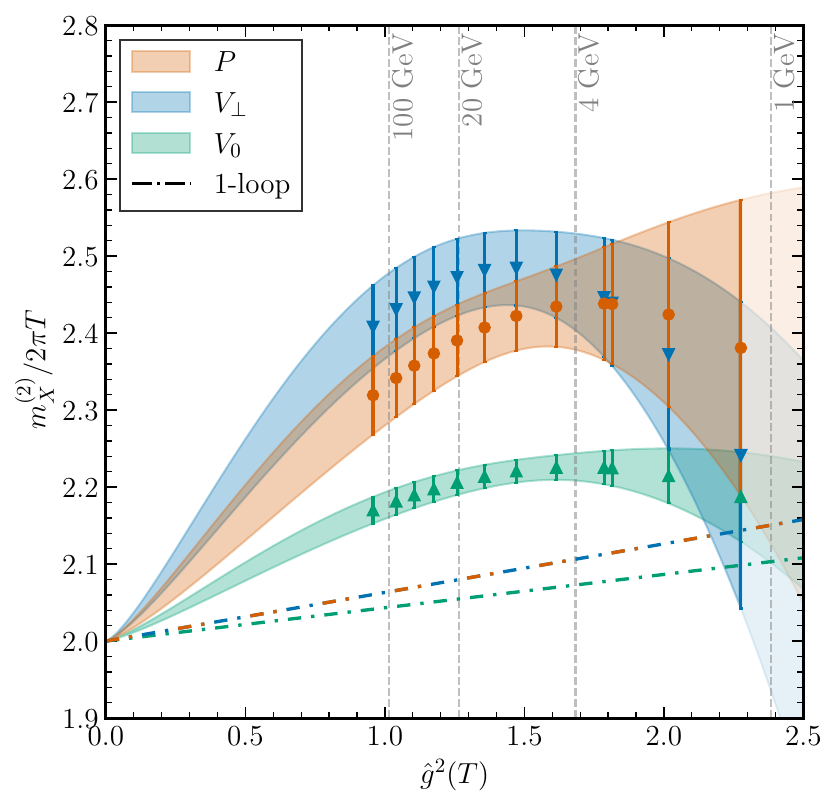}
    \caption{
        Left: Temperature dependence as a function of $\hat{g}^2(T)$ of continuum mesonic screening masses divided by $2\pi T$, in various channels for the $n=0$ (empty markers) and $n=1$ (full markers) sectors.
        Bands represent $1$ standard deviation intervals of the non-perturbative determinations, while dashed and dash-dotted lines of corresponding color denote 1-loop perturbative predictions in the $n=0$ and $n=1$ sectors respectively.
        Gray vertical lines indicate representative temperature values.
        Right: As in the left panel but for the $n=2$ sector.
    }
    \label{fig:spectrum_vs_temp}
\end{figure*}

The same strategy is applied to the computation of the hyperfine splitting in the static sector with increased precision with respect to~\cite{DallaBrida:2021ddx}.
Since the leading contribution starts at $\ordersymbol(g^4)$, the fit ansatz is modified accordingly
\begin{equation}\label{eq:full_split}
\begin{multlined}
    \dfrac{m^{(0)}_{\Vt}-m^{(0)}_P}{2\pi T} = \left( s_4\, \hat{g}^4(T) + s_5\, \hat{g}^5(T) + s_6\, \hat{g}^6(T)\right) \\
                                + \left(\dfrac{a}{L_0}\right)^2\!\!\! \left(d_{2,4}^\mathrm{X}\, \hat{g}^4(T) + d_{2,5}^\mathrm{X}\, \hat{g}^5(T)\right)
                                + d_{3,4}^\mathrm{X} \left(\dfrac{a}{L_0}\right)^3\!\!\! \hat{g}^4(T) ,
\end{multlined}
\end{equation}
where the coefficient $s_4=\num{0.002376}\dots$ is fixed to the perturbative value~\cite{Ce:2025ihd}.
The \textsc{mod} fit yields $\chi^2/\mathrm{d.o.f.}=1.30$.
The results of this analysis are summarized in Table~\ref{tab:cont_temp_split} in Appendix~\ref{sec:cont_table}.
The continuum-limit result as a function of the temperature is obtained with all $d_{i,j}$ in Eq.~\eqref{eq:full_split} set to zero and
\begin{equation}
\begin{gathered}
    s_5 = \num{0.0058(5)} , \quad s_6 = \num{-0.0016(4)} , \\ \textrm{corr}(s_5,s_6) = \num{-0.9946} .
\end{gathered}
\end{equation}
We note that, with the current high level of precision, an interpolation of the continuum data using only a single phenomenological $\ordersymbol(g^4)$ term as a free parameter does not give a satisfactory fit and contributions from higher-order terms are necessary to achieve an acceptable quality.

In the non-static $n=1$ sector, we find the hyperfine splitting to be compatible with zero within statistical fluctuations for all temperatures and lattice spacings.
As shown in the left panel of Fig.~\ref{fig:spectrum_vs_temp}, the continuum extrapolation of $m^{(1)}_{\Vt}$ is slightly higher than that of $m^{(1)}_P$, but the difference is not statistically significant.
At the same time, the absolute errors on this splitting are smaller than the value of the $n=0$ splitting, especially at the lower temperatures.
The data therefore indicate that spin-dependent effects in the non-static sector are suppressed relative to the static-sector ones.

\section{Discussion and conclusions}\label{sec:conclusion}



We measured the mesonic screening masses in the $P$, $\Vt$ and $V_0$ channels and their chiral partners $S$, $A_\transverse$ and $A_0$ in the $n=0,1$ and $2$ Matsubara sectors over a wide range of temperatures.
The static ($n=0$) measurements for the $P$ and $V_\perp$ channels reach unprecedented precision, while for the static $V_0$ channel and the non-static sectors ($n=1,2$) we report the first determinations in the temperature range from \qty{1}{\GeV} to \qty{165}{\GeV}.
The latter $S$, $A_\transverse$ and $A_0$ channels are linked to the former $P$, $\Vt$ and $V_0$ by Abelian and non-Abelian axial WTIs that, in the absence of anomalous and spontaneous symmetry breaking, predict degeneracy between the scalar and the pseudoscalar, and between the vector and the axial-vector.
These degeneracies are fully confirmed by our data at all temperatures considered.
In particular for the $n=0$ sector, where masses are the most precise, the differences $m^{(0)}_S-m^{(0)}_P$ and $m^{(0)}_{A_\transverse}-m^{(0)}_{\Vt}$ are non-zero at finite lattice spacing but in the continuum limit extrapolate to values compatible with zero.
In units of $2\pi T$, their continuum central values are smaller in absolute value than \qty{0.3}{\permil} and \qty{0.2}{\permil}, respectively, even at the lowest temperature (see Appendix~\ref{app:WTIs}), confirming the restoration of chiral symmetry to this level of accuracy.
The difference $m^{(0)}_{A_0}-m^{(0)}_{V_0}$ and the three differences in each of the $n=1,2$ sectors are compatible with zero at finite lattice spacing, although within (much) larger statistical errors.
In the Matsubara sectors $n=1,2$ we also measured the mesonic masses in the $V_3$ and $A_3$ channels and explicitly verified that they agree within errors with those extracted from $V_0$ and $A_0$ respectively, as expected by the WTIs in Appendix~\ref{app:WTIs}.
Based on these considerations, in the following, we focus on the masses in the $P$, $\Vt$ and $V_0$ channels only.

To scrutinize in detail the temperature dependence induced by the dynamics, we introduce in Eq.~\eqref{eq:gmu} the function $\hat g^2 (T)$ corresponding to the 5-loop definition of the strong coupling constant in the $\MSbar$ scheme at the renormalization scale $\mu=2\pi T$.
For our purposes, this is just a function of the temperature $T$, suggested by the effective theory, that we use to analyze our results and compare them with perturbation theory, see Ref.~\cite{DallaBrida:2021ddx} for more details.
Our final results for the continuum-extrapolated screening masses at the 12 temperatures considered are reported in Table~\ref{tab:continuum_vs_temp_table}, and shown in Fig.~\ref{fig:spectrum_vs_temp} as a function of $\hat{g}^2(T)$.
The dashed lines show the central values of the effective-theory predictions through next-to-leading order (NLO), evaluated using this definition of the coupling~\cite{Laine:2003bd,Brandt:2014uda}.

\begin{table*}[t]
    \centering
    \caption{%
        Continuum screening masses in the static and non-static $P$, $\Vt$ and $V_0$ channels, together with the static hyperfine splitting $(m^{(0)}_{\Vt}-m^{(0)}_P)/2\pi T$, determined as described in the main text evaluated at the 12 temperature values considered in this work.
    }
    \label{tab:continuum_vs_temp_table}
    \begin{tabular}{%
            c%
            S[table-format=1.4(1)]%
            S[table-format=1.4(2)]%
            S[table-format=1.3(2)]%
            S[table-format=1.5(2)]%
            !{\hspace{1.75em}}%
            S[table-format=1.3(2)]%
            S[table-format=1.3(2)]%
            S[table-format=1.4(2)]%
            !{\hspace{1.75em}}%
            S[table-format=1.2(2)]%
            S[table-format=1.2(2)]%
            S[table-format=1.3(2)]%
        }
        \midrule
            & \multicolumn{4}{c}{$n=0$}
            & \multicolumn{3}{c}{$n=1$}
            & \multicolumn{3}{c}{$n=2$}\\
        \cmidrule(lr{1.375em}){2-5}\cmidrule(l{-0.375em}r{1.375em}){6-8}\cmidrule(l{-0.375em}r){9-11}
        {$T$ (\unit{GeV})}
        & {$\displaystyle\frac{m^{(0)}_P}{2\pi T}$}
        & {$\displaystyle\frac{m^{(0)}_{\Vt}}{2\pi T}$}
        & {$\displaystyle\frac{m^{(0)}_{V_0}}{2\pi T}$}%
        & {$\displaystyle\frac{m^{(0)}_{\Vt}-m^{(0)}_P}{2\pi T}$}
        & {$\displaystyle\frac{m^{(1)}_P}{2\pi T}$}
        & {$\displaystyle\frac{m^{(1)}_{\Vt}}{2\pi T}$}
        & {$\displaystyle\frac{m^{(1)}_{V_0}}{2\pi T}$}%
        & {$\displaystyle\frac{m^{(2)}_P}{2\pi T}$}
        & {$\displaystyle\frac{m^{(2)}_{\Vt}}{2\pi T}$}
        & {$\displaystyle\frac{m^{(2)}_{V_0}}{2\pi T}$}%
        \\
        \midrule
            $T_0$ & 1.0203(5) & 1.0260(5) & 1.099(3) & 0.00598(9) & 1.116(4) & 1.125(6) & 1.0610(5) & 2.32(5) & 2.41(5) & 2.170(17) \\
    $T_1$ & 1.0206(5) & 1.0276(5) & 1.108(3) & 0.00718(9) & 1.126(4) & 1.137(6) & 1.0658(5) & 2.34(5) & 2.43(5) & 2.181(17) \\
    $T_2$ & 1.0207(5) & 1.0287(5) & 1.114(3) & 0.00820(9) & 1.134(4) & 1.145(6) & 1.0696(5) & 2.36(5) & 2.45(5) & 2.189(17) \\
    $T_3$ & 1.0206(5) & 1.0298(5) & 1.122(3) & 0.00939(9) & 1.143(4) & 1.154(6) & 1.0735(5) & 2.37(5) & 2.46(5) & 2.197(17) \\
    $T_4$ & 1.0203(4) & 1.0311(5) & 1.130(3) & 0.01090(10) & 1.153(4) & 1.165(6) & 1.0780(5) & 2.39(5) & 2.47(5) & 2.206(16) \\
    $T_5$ & 1.0196(5) & 1.0323(5) & 1.140(3) & 0.01285(10) & 1.165(4) & 1.178(6) & 1.0832(4) & 2.41(4) & 2.48(5) & 2.214(15) \\
    $T_6$ & 1.0184(5) & 1.0336(5) & 1.152(3) & 0.01531(13) & 1.178(4) & 1.192(6) & 1.0890(5) & 2.42(4) & 2.48(5) & 2.221(15) \\
    $T_7$ & 1.0161(7) & 1.0349(7) & 1.165(4) & 0.01872(19) & 1.194(5) & 1.209(7) & 1.0958(6) & 2.43(5) & 2.48(6) & 2.225(16) \\
    $T_8$ & 1.0125(11) & 1.0359(10) & 1.182(5) & 0.0233(3) & 1.213(8) & 1.228(9) & 1.1034(9) & 2.44(7) & 2.45(8) & 2.225(22) \\
    $T_9$ & 1.0117(11) & 1.0360(10) & 1.184(6) & 0.0241(3) & 1.217(8) & 1.231(10) & 1.1046(10) & 2.44(8) & 2.44(8) & 2.225(23) \\
    $T_{10}$ & 1.0058(17) & 1.0363(16) & 1.202(9) & 0.0302(6) & 1.238(12) & 1.253(15) & 1.1126(15) & 2.42(12) & 2.37(12) & 2.21(4) \\
    $T_{11}$ & 0.996(3) & 1.0357(25) & 1.224(14) & 0.0390(10) & 1.263(19) & 1.277(23) & 1.1213(24) & 2.38(19) & 2.24(20) & 2.19(6)
\\
        \midrule\midrule
    \end{tabular}
\end{table*}

Interestingly, the hierarchy of masses predicted by perturbation theory is qualitatively reproduced by the non-perturbative results, in particular the inverted hierarchy between the $V_0$ masses in the $n=0$ and $n=1$ sectors.
Still, large deviations between the non-perturbative results and the NLO perturbative predictions are observed in several channels over much of the temperature range explored.
The results for the $P$ and $\Vt$ channels in the $n=0$ sector confirm what has been observed in Ref.~\cite{DallaBrida:2021ddx}, namely that higher-order contributions are significant up to the electroweak scale, lowering the screening masses with respect to the NLO perturbative prediction and lifting the degeneracy between the two channels.
At the highest temperature, the shifts $m_X^{(0)}/(2\pi T)-1$ are about \qty{35}{\percent} and \qty{17}{\percent} smaller than the common one-loop correction for $X=P$ and $\Vt$, respectively.
At the lowest temperature, the pseudoscalar mass is compatible with $2\pi T$, while the transverse vector mass remains about \qty{3.6}{\percent} above it.

The $V_0$ channel in the $n=1$ sector shows a comparatively smaller but still significant difference with respect to the one-loop correction to the free-theory value.
$m^{(1)}_{V_0}/2\pi T-1$ is about \qty{20}{\percent} larger than the one-loop result at the higher temperatures, with a significance of 20 times the error, and closer to one-loop at the lower temperatures.
The effect of higher-order dynamics is instead much larger in the $V_0$ channel in the $n=0$ sector and in the $P$ and $\Vt$ channels in the $n=1$ sector, where $m^{(0)}_{V_0}/2\pi T-1$ is roughly \qty{45}{\percent} larger and $m^{(1)}_{X}/2\pi T-1$ with $X=P,\Vt$ is \num{60}--\qty{75}{\percent} larger than the respective one-loop prediction.
These effects are roughly 10 times the error on our results.
The deviations relative to the one-loop correction are even larger in the $n=2$ sector, where, however, the continuum masses have larger uncertainties.

\begin{figure}[t]
    \includegraphics[width=\columnwidth]{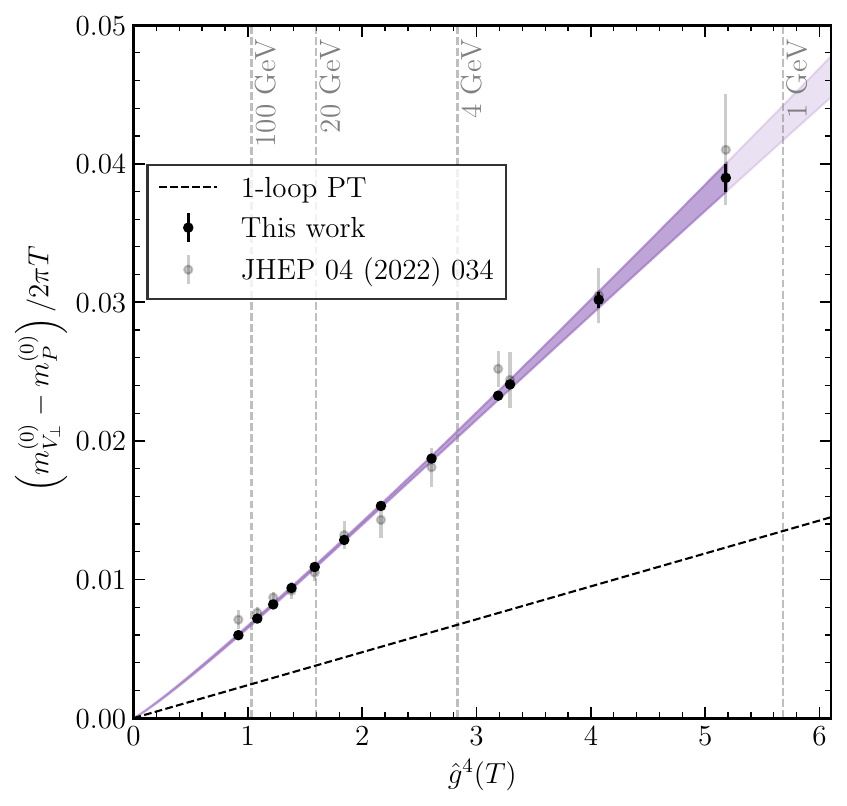}
    \caption{
        Temperature dependence of the hyperfine splitting between $\Vt$ and $P$ channels in the static sector.
        Black points denote the present determination, while the solid purple band corresponds to the \textsc{mod} combined global fit of Eq.~\eqref{eq:full_split} and Table~\ref{tab:cont_temp_split}.
        Shaded points are the results of Ref.~\cite{DallaBrida:2021ddx}.
        The dashed line shows the leading-order perturbative prediction~\cite{Ce:2025ihd,Bala:2025ilf}.
    }
    \label{fig:splitting_tdep_n0}
\end{figure}

The high-precision determination of the hyperfine splitting in the static sector further sharpens this picture.
The leading-order contribution to the hyperfine splitting starts at $\ordersymbol(g^4)$, and at this order is computable in perturbation theory~\cite{Ce:2025ihd,Bala:2025ilf}, while non-perturbative effects from the string tension contribute starting at $\ordersymbol(g^5)$.
As shown in Fig.~\ref{fig:splitting_tdep_n0}, the leading-order perturbative result accounts only for approximately one third of the splitting, even at the highest temperature for which we have data.
The current data confirm the previous determination of Ref.~\cite{DallaBrida:2021ddx} and improve its precision by up to an order of magnitude, and at this level of accuracy a description based on a single phenomenological $\ordersymbol(g^4)$ term is no longer sufficient.
Instead, the data are described by a fit with the perturbative $g^4$ coefficient and additional $g^5$ and $g^6$ terms.
The latter account for roughly two-thirds of the splitting in the explored temperature range.
The large size of higher-order contributions could be explained by non-perturbative effects due to long-distance interactions contributing to the normalization of the wave function, and in turn to the ultralocal spin-splitting contribution in the effective theory~\cite{Ce:2025ihd,Bala:2025ilf}.
A non-perturbative matching to the effective theory is needed to properly quantify this effect.

The hyperfine splitting in the $n=1$ sector is observed to be compatible with zero.
In the effective theory, the relevant wave function has a node at the origin, so the leading perturbative contribution vanishes.
Our numerical computation suggests that higher-order terms, including non-perturbative contributions, are also suppressed in the $n=1$ sector.
Analogous considerations apply to the $n=2$ sector, albeit the non-perturbative computation has much larger errors.

Mesonic screening masses probe the propagation of quark–antiquark excitations in the thermal medium and provide information on the interactions between quarks and gluons in the plasma.
The results reported here are consistent with a weakly interacting quark–gluon plasma at very high temperatures, but with a dynamics which retains very significant non-perturbative effects up to the electroweak scale.
This applies also to the non-static sectors of the theory that share the same medium interactions of the thermal spectral functions.

The effective theory approach and the perturbative results remain instrumental to parametrize the non-perturbative results with the correct behavior at asymptotically high temperatures.
However, a quantitative description of the screening masses requires including non-perturbative dynamics in the effective theory.

\begin{acknowledgments}
This work is partially supported by ICSC \--- Centro Nazionale di Ricerca in High Performance Computing, Big Data and Quantum Computing, funded by the European Union \--- NextGenerationEU.
The work of M.C.\ is partially supported by the ``Rita Levi Montalcini'' program for young researchers of the Italian Ministry of University and Research (MUR).
The work of P.R.\ is partially supported by the ``RIKEN Special Postdoctoral Researcher'' program.
We acknowledge the EuroHPC Joint Undertaking for awarding this project access to the EuroHPC supercomputer MareNostrum 5, hosted by Barcelona Supercompting Center (BSC), Spain and the MareNostrum 5 consortium through a EuroHPC Extreme Access call, project no.~EHPC-EXT-2024E01-033.
We also acknowledge PRACE for awarding us access to the HPC system MareNostrum 4 at the Barcelona Supercomputing Center, proposals no.~2018194651 and 2021240051, where some of the gauge configurations used in this paper have been generated.
The R\&D has been carried out on the PC clusters Wilson and Knuth at Milano-Bicocca, and on the EuroHPC supercomputer Leonardo, hosted by CINECA, thanks to the computer time awarded by the ICSC, project no.~1458432.
We thank all these institutions for the technical support.
\end{acknowledgments}

\appendix

\section{Ward--Takahashi identities}\label{app:WTIs}
In this appendix we collect the Ward--Takahashi identities (WTIs) expected to hold in the continuum limit from which degeneracy relations among mesonic screening masses follow\footnote{Here we derive the chiral WTIs we are interested in the formal continuum limit.
A rigorous derivation, which leads to the same conclusions, can be obtained by assuming the fermions to be discretized by a lattice Dirac operator that satisfies the Ginsparg--Wilson relation~\cite{Ginsparg:1981bj}, see Ref.~\cite{Giusti:2002rx} for the details.
Moreover, in this appendix we use the same notation as in the rest of the paper since the ambiguity is easily resolved from the context.}.
We work in the massless limit and assume that the chiral symmetry $\mathrm{U}(\Nf)_L\times\mathrm{U}(\Nf)_R$ is effectively restored at the temperatures considered.

\subsection{Non-Abelian vector WTIs}
Using as interpolating operators $V^a_0(0)$ and $V^a_3(0)$, performing a non-singlet local vector transformation, differentiating with respect to $x_0$ and $x_3$ respectively, and assuming $x\neq 0$, the conservation of the non-singlet vector current in the massless limit implies
\begin{equation}
\partial^2_0\!\!    \int \diff\bs{x}_\transverse\! \la V_0^a(x)V_0^a(0)\ra  =
\partial^2_3\!\!    \int \diff\bs{x}_\transverse\! \la V_3^a(x)V_3^a(0)\ra  \, .
\end{equation}
By combining this WTI with Eq.~\eqref{eq:twopoint_generic}, it follows that $m^{(n)}_{V_3}=m^{(n)}_{V_0}$ for $|n|>0$, while for $n=0$ the $C^{(0)}_{V_3}(x_3)$ correlator vanishes.



\begin{figure*}[t]
    \centering
    \includegraphics[width=\linewidth]{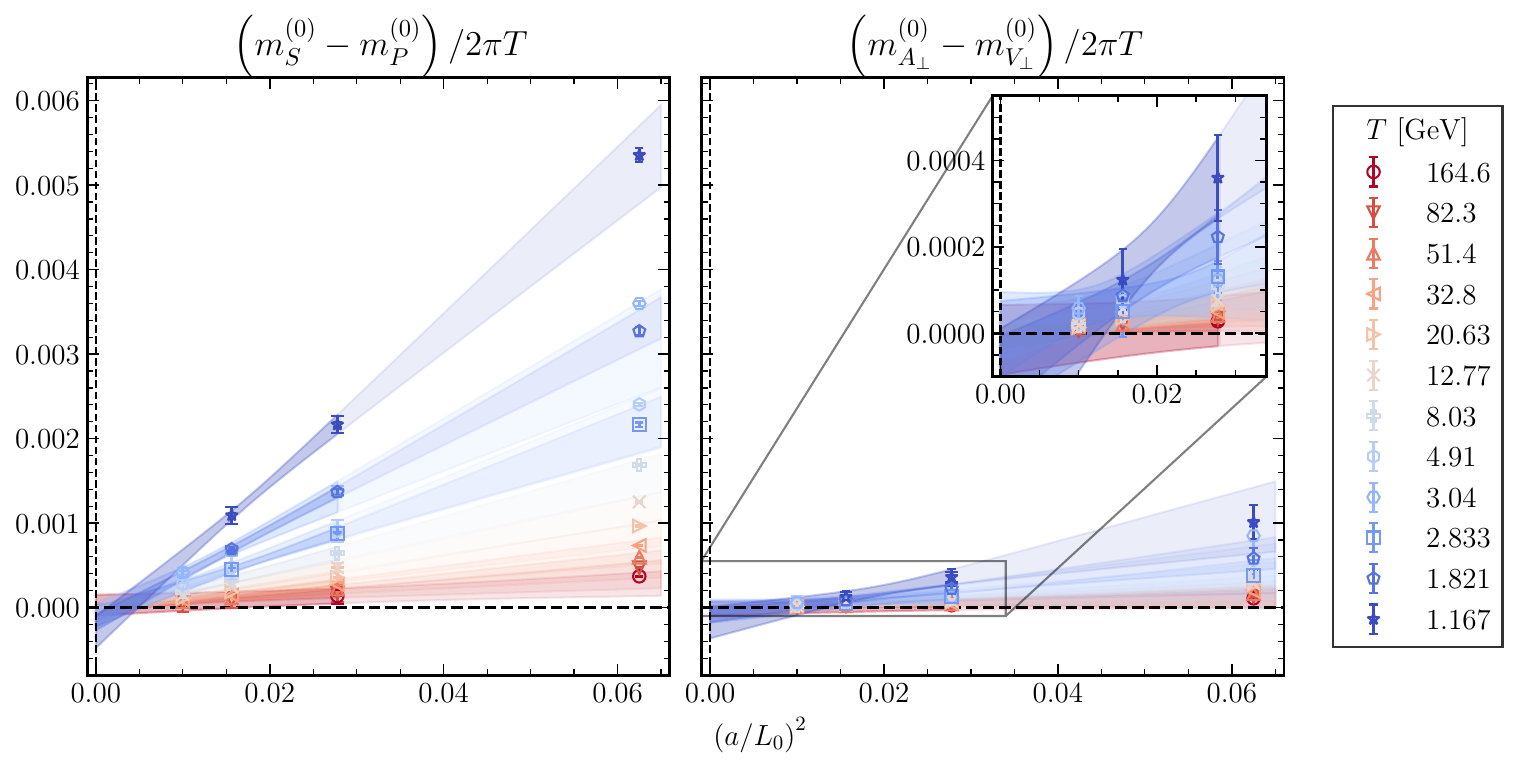}
    \caption{The differences $m^{(0)}_S - m^{(0)}_P$ (left) and
    $m^{(0)}_{A_\transverse}-m^{(0)}_{V_\transverse}$ (right) in the static sector at all temperatures and lattice spacings in units of $2\pi T$. Bands correspond to a combined fit excluding data at $L_0/a=4$, including a temperature-dependent $\ordersymbol(a^2)$ lattice artifact, and leaving the continuum limit at each temperature unconstrained.}
    \label{fig:chiral_split_continuum}
\end{figure*}

\subsection{Non-Abelian axial WTIs}
Analogously to the previous subsection,  using as interpolating operators $A^a_0(0)$ and $A^a_3(0)$, performing a non-singlet local axial transformation, assuming restoration of chiral symmetry, differentiating with respect to $x_3$ and $x_0$ respectively, and assuming $x\neq 0$, in the massless limit we obtain
\begin{equation}
\partial^2_0\!\!    \int \diff\bs{x}_\transverse\! \la A_0^a(x)A_0^a(0)\ra  =
\partial^2_3\!\!    \int \diff\bs{x}_\transverse\! \la A_3^a(x)A_3^a(0)\ra  \, .
\end{equation}
By combining this WTI with Eq.~\eqref{eq:twopoint_generic}, it follows that $m^{(n)}_{A_3}=m^{(n)}_{A_0}$ for $|n|>0$, while for $n=0$ the $C^{(0)}_{A_3}(x_3)$ correlator vanishes.

\subsection{Non-Abelian integrated axial WTIs}
Using as interpolating operator $A^b_\nu(z)V^c_\nu(y)$ (no summation over $\nu$), performing a non-singlet local axial transformation, and assuming restoration of chiral symmetry, the integrated WTI in the massless limit reads
\begin{equation}
    \bigl\langle V^a_\nu(z) V^a_\nu(y) \bigr\rangle = \bigl\langle A^a_\nu(z) A^a_\nu(y) \bigr\rangle \,,
\end{equation}
which implies the degeneracy $m_{V_0}^{(n)}  = m_{A_0}^{(n)}$ and $m_{\Vt}^{(n)}  = m_{\At}^{(n)}$ in every Matsubara sector $n$.
Similarly, from the interpolating operator $P^b(z) S^0(y)$ one obtains
\begin{equation}
    2\,\bigl\langle P^a(z) P^a(y) \bigr\rangle = -\frac{1}{\Nf}\bigl\langle S^0(z) S^0(y) \bigr\rangle \,,
\end{equation}
and from $S^b(z)P^0(y)$,
\begin{equation}
    2\, \bigl\langle S^a(z) S^a(y) \bigr\rangle = -\frac{1}{\Nf}\bigl\langle P^0(z) P^0(y) \bigr\rangle \,,
\end{equation}
which imply $m_{P}^{(n)} = m_{S^0}^{(n)}$ and $m_{S}^{(n)} = m_{P^0}^{(n)}$ for every $n$.

\subsection{Abelian integrated axial WTIs}
 Using the singlet interpolating operator $P^0(z)S^0(y)$ and performing a singlet axial transformation, the integrated WTI in the massless limit reads
\begin{equation}
\hspace{-0.25cm} \bigl\langle S^0(z) S^0(y) \bigr\rangle + \bigl\langle P^0(z) P^0(y) \bigr\rangle = \Nf \bigl\langle Q\,P^0(z) S^0(y) \bigr\rangle \,,
\end{equation}
where $Q$ is the topological charge. When the non-trivial topological sectors are heavily suppressed,\footnote{%
In the range of temperatures relevant for this work, the effects induced by topology on the correlators are expected to be several orders of magnitude below the per-mille level.
See Ref.~\cite{DallaBrida:2021ddx} for a detailed discussion.
} this WTI implies $m_{S^0}^{(n)} = m_{P^0}^{(n)}$.
For the non-singlet analogue, the interpolating operator $P^a(z)S^a(y)$ leads to
\begin{equation}
\hspace{-0.25cm}    \bigl\langle S^a(z) S^a(y) \bigr\rangle + \bigl\langle P^a(z) P^a(y) \bigr\rangle = \Nf \bigl\langle Q\,P^a(z) S^a(y) \bigr\rangle \,,
\end{equation}
and therefore $m_{S}^{(n)}=m_{P}^{(n)}$.
Together with the non-singlet relations above, we finally have $m_{S}^{(n)}=m_{P}^{(n)}=m_{S^0}^{(n)} = m_{P^0}^{(n)}$ for any $n$.

\subsection{Discretization effects and continuum limit}

As a consequence of the previous WTIs, an independent set of mesonic screening masses in the continuum is given by $m_{P}^{(n)}$,  $m_{\Vt}^{(n)}$, and  $m_{V_0}^{(n)}$ in each Matsubara sector $n$.
On the lattice with $O(a)$-improved Wilson fermions, the axial WTIs are explicitly broken for any $a\neq 0$, and the above identities among masses are broken by $a^2$.
The only exception is the relation $m^{(n)}_{V_3}=m^{(n)}_{V_0}$ for $n>0$, which remains exact at finite lattice spacing since the vector subgroup of chiral transformations is preserved on the lattice with massless Wilson fermions.

Indeed, we observe that for all $n>0$, $T$ and $a$, the difference $m^{(n)}_{V_3}-m^{(n)}_{V_0}$ is compatible with 0.
The differences $m^{(0)}_{S}-m^{(0)}_{P}$ (left plot) and $m_{A_\transverse}^{(0)}-m_{V_\transverse}^{(0)}$ (right plot) for the $n=0$ sector, for which we have the most precise data, are shown in Fig.~\ref{fig:chiral_split_continuum} as a function of the lattice spacing.
Both differences turn out to be positive with  $m^{(0)}_{S}-m^{(0)}_{P}$ larger than $m^{(0)}_{A_\transverse}-m^{(0)}_{V_\transverse}$ at fixed $T$ and $a$.
In units of $2\pi T$ they decrease with temperature, and they extrapolate to zero linearly in $a^2$ as expected.

\begin{figure}[t]
    \centering
    \includegraphics[width=\columnwidth]{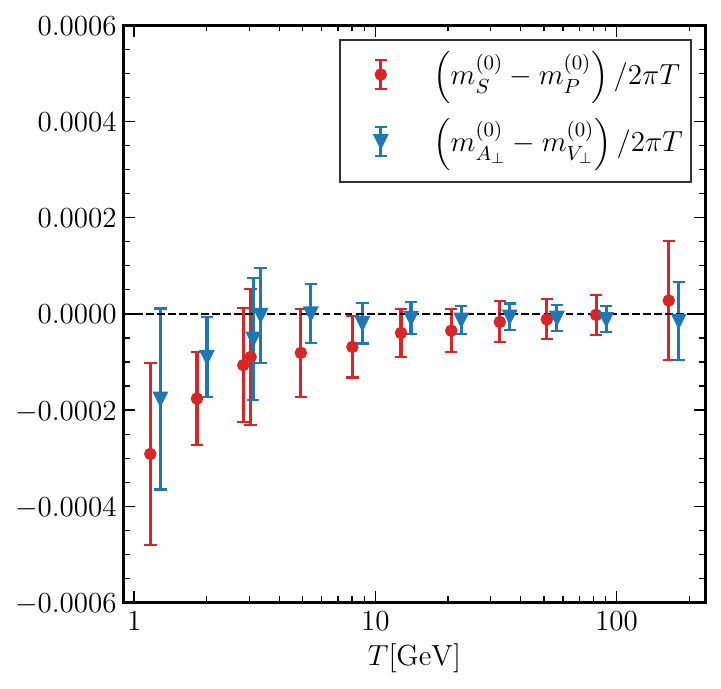}
     \caption{Temperature dependence of the differences $m^{(0)}_S - m^{(0)}_P$ (red points) and
    $m^{(0)}_{A_\transverse}-m^{(0)}_{V_\transverse}$ (blue triangles) in units of $2\pi T$ in the continuum.}
    \label{fig:chiral_split_tdep}
\end{figure}

In Fig.~\ref{fig:chiral_split_tdep} their continuum-extrapolated values are plotted as a function of the temperature.
Their absolute values are not larger than \qty{0.3}{\permil} in units of $2\pi T$, and always compatible with zero.
This confirms that, at the level of precision that we reached, chiral symmetry is restored within the range of temperatures considered.

Due to the larger statistical errors, $m^{(0)}_{A_0}-m^{(0)}_{V_0}$ and the differences in the $n=1$ and $n=2$ sectors are compatible with zero at all lattice spacings.
The precision ranges from about \qty{1}{\percent} in the $n=2$ sector to about \qty{0.1}{\percent} for $m^{(1)}_{A_0}-m^{(1)}_{V_0}$.

\section{Perturbative results}\label{app:pert}
In this appendix, we summarize the perturbative evaluation of mesonic screening masses at the next-to-leading order in high-temperature perturbation theory.

Bosonic and fermionic fields are expanded in Matsubara modes, $A_\mu(k,\bs{x})$ and $\psi (k,\bs{x})$, $\bar \psi (k,\bs{x})$ with frequencies $\omega_k = 2 k \pi T$ and $\nu_k = (2 k +1) \pi T$, respectively.
To study the physics that takes place at distances much larger than $1/T$, the non-zero bosonic Matsubara modes can be integrated out, yielding a three-dimensional effective theory called Electrostatic QCD (EQCD)~\cite{Ginsparg:1980ef,Appelquist:1981vg} whose action is
\begin{equation}\label{eq:EQCD}
\begin{aligned}
S_{\rm EQCD}^{ } \,  = \, \int \diff\bs{x}\,
\left\{
 \frac{1}{2} \Tr \left[ F_{ij}^{ }F_{ij}^{ } \right] \right. & \\ 
   {}+ \Tr\left[\left(D_j^{ } A_0^{ } \right)\left(D_j^{ } A_0^{ } \right) \right]
  + m_{\rm E}^2 & \Tr \left[ A_0^2 \right] \, + \, \dots \,\left.\right\} ,
\end{aligned}
\end{equation}
where $ [ D_i^{ },D_j^{ } ]=-\I g_{\rm E}^{ } F_{ij}^{ } $ with the covariant derivative defined as $ D_i^{ }=\partial_i^{ }-\I g_{\rm E}^{ }A_i^{ }$ and $i,j=1,2,3$.
The dots stand for higher-dimensional operators~\cite{Laine:2016hma}.
As a result, the effective theory describes the non-perturbative dynamics of the spatial (static) gauge fields $A_i^{ }$ coupled to a massive (static) scalar field $A_0^{ }$ in the adjoint representation of the three-dimensional gauge group~\cite{Linde:1980ts}.
As usual, the effects of the non-static modes are encoded in the matching coefficients $g_{\rm E}$, $m_{\rm E}$, and in higher-order matching coefficients.

At high temperatures, each fermionic Matsubara mode behaves as a three-dimensional field with a mass of the order of its Matsubara frequency.
The low-energy dynamics of such fields is conveniently described by a non-relativistic effective field theory~\cite{Huang:1995tz,Caswell:1985ui,Brambilla:1999xf}.
Decomposing the Dirac fields into two-component spinors $\psi (k,\bs{x})= (\chi (k,\bs{x}), \phi (k,\bs{x}) )$ and $\bar \psi (k,\bs{x})= (\bar \phi (k,\bs{x}), \bar \chi (k,\bs{x}) )$, one obtains the following effective action
\begin{equation}\label{eq:NRQCD}
\mathclap{\begin{aligned}
  S_{\rm NRQCD}^{ }  = \I \int \diff\bs{x} \, \biggl\{ &\\
  \sum_{k\geq 0}\biggl[
  \bar{\chi} (k,\bs{x}) \bigl[ M_k &-g_{\rm E}^{} A_0^{} +D_3^{ } -\dfrac{\bs{\nabla}_\transverse^2}{2\nu_k} \bigr] \chi (k,\bs{x}) \\
{}+ \bar{\phi} (k,\bs{x}) \bigl[ M_k &-g_{\rm E}^{} A_0^{} -D_3^{ } -\dfrac{\bs{\nabla}_\transverse^2}{2\nu_k} \bigr] \phi (k,\bs{x}) \biggr]\\
{}- \sum_{k< 0}\biggl[
  \bar{\chi} (k,\bs{x}) \bigl[ M_k &+g_{\rm E}^{} A_0^{} -D_3^{ } +\dfrac{\bs{\nabla}_\transverse^2}{2\nu_k} \bigr] \chi (k,\bs{x}) \\
{}+ \bar{\phi} (k,\bs{x}) \bigl[ M_k &+g_{\rm E}^{} A_0^{} +D_3^{ } +\dfrac{\bs{\nabla}_\transverse^2}{2\nu_k} \bigr] \phi (k,\bs{x}) \biggr]
\biggr\} + \ldots \,
\end{aligned}}
\end{equation}
where the matching coefficients $M_k$ represent the effective mass of the Matsubara modes while the omitted terms denote higher-order operators suppressed by powers of the temperature.

Finally, the matching coefficients have been computed in perturbation theory: at order $O(g^2)$, for $N_f=3$, they are given by
\begin{equation}\label{PTmatch}
  g_{\rm E}^2=g^2 T \, , \;
  m^2_{\rm E} = \dfrac{3}{2} (gT)^2\, , \;
M_k = |\nu_k| +\frac{g^2 T^2}{6 |\nu_k|} \, ,
\end{equation}  
where $g$ is the QCD coupling, see Refs.~\cite{Laine:2003bd,Brandt:2014uda,Giusti:2024mwq} for more details and for unexplained notation.

Mesonic screening masses are extracted from the long-distance behavior of spatial correlation functions of quark bilinear operators.
At leading order, they are degenerate within each Matsubara sector and are given by
\begin{equation}
m_{\mathrm{free}}^{(n=0)} = 2 \pi T \; ; \quad m_{\mathrm{free}}^{(n>0)} = 2n \pi T \, .
\end{equation}
The next-to-leading-order corrections have been computed in~\cite{Laine:2003bd,Brandt:2014uda} and they are obtained by solving a Schrödinger-like non-relativistic equation of motion for the interpolating operator associated to a given channel in a specific Matsubara sector, see Refs.~\cite{Laine:2003bd,Brandt:2014uda,Giusti:2024mwq} for the details.
For the $n=0,1,2$ sectors, they are given by
\begin{equation}
\begin{aligned}
    \dfrac{m_{\mathrm{1loop},X}^{(n=0)}}{2 \pi T} &= \dfrac{1.93878278}{6 \pi^2} g^2 \quad \mbox{for} \quad X=P,V_\transverse\,,\\
    \dfrac{m_{\mathrm{1loop},V_0^{}}^{(n=0)}}{2 \pi T} &= \dfrac{4.2564324}{6 \pi^2} g^2\,, \\
    \dfrac{m_{\mathrm{1loop},X}^{(n=1)}}{2 \pi T}      &= \dfrac{4.4318702}{6 \pi^2} g^2 \quad \mbox{for} \quad X=P,V_\transverse\, , \\
    \dfrac{m_{\mathrm{1loop},V_0^{}}^{(n=1)}}{2 \pi T} &= \dfrac{3.1591254}{6 \pi^2} g^2\,,\\
    \dfrac{m_{\mathrm{1loop},X}^{(n=2)}}{2 \pi T}      &= \dfrac{3.7399214}{6 \pi^2} g^2 \quad \mbox{for} \quad X=P,V_\transverse\,,\\
    \dfrac{m_{\mathrm{1loop},V_0^{}}^{(n=2)}}{2 \pi T} &= \dfrac{2.562426}{6 \pi^2} g^2\,,
\end{aligned}
\end{equation}
results that we have explicitly re-derived and confirmed.

\subsection{Hyperfine splitting}
The hyperfine splitting between the $P$ and $V_\transverse$ channels in the $n=1,2$ Matsubara sectors can be analyzed following the same framework as in the static sector~\cite{Ce:2025ihd}.
In perturbation theory, the leading-order splitting arises through a spin-dependent contact interaction $U(\bs{x}_\transverse)\propto \delta(\bs{x}_\transverse)$ that contributes to the potential in the Schrödinger equation; $\bs{x}_\transverse$ denotes the transverse spatial separation between the quark and antiquark constituting the mesonic bilinear, with the screening direction taken along $x_3$.
Since this contribution is suppressed by the temperature, it can be treated as a perturbation of the spin-independent Schrödinger equation.
Denoting by $|\psi_0(\bs{x}_\transverse)\rangle$ the normalized next-to-leading solution of the unperturbed Schrödinger equation, the resulting hyperfine splitting is proportional to the expectation value of the contact interaction, $\langle \psi_0 |U |\psi_0\rangle \propto |\psi_0 (0)|^2$.

In the static sector, the ground-state wave function is an $s$-wave and therefore has a non-vanishing value at the origin.
Although the spin-dependent interaction is localized at short distances, the normalization condition, $||\psi_0||^2=1$, implies that $\psi_0(0)$ depends on the wave function over the entire spatial domain and, consequently, it is sensitive to the long-distance, non-perturbative infrared dynamics.
On the contrary, for the $n=1,2$ Matsubara sectors, the wave function vanishes at the origin, $\psi_0(0)=0$, implying that the leading-order contribution to the hyperfine splitting due to the contact interaction vanishes.

\section{Screening masses in the free lattice theory}\label{app:free}

In this appendix we report the results for the non-singlet mesonic screening masses in the free theory on the lattice generalizing to $n>0$ those reported in Ref.~\cite{DallaBrida:2021ddx}.
At tree level, the screening masses are independent of the mesonic channel.
For shift vector $\bs{\xi}=(1,0,0)$, they are obtained by minimizing
\begin{equation}
m^{(n)}_{\mathrm{free}}(a) = 2 \hat\omega (p) + 2 \hat\omega (q)
\end{equation}
where the function $\hat \omega (p)$ is defined in Ref.~\cite{DallaBrida:2021ddx}.
The two momenta $p=(p_0,p_1,0)$ and $q=(q_0,q_1,0)$ satisfy the constraint $p_0-q_0+ n \pi/L_0=0$ and $p_1-q_1+ n\pi/L_0=0$.
For the $n=1$ sector, the minimum is attained for the same momentum as in the static case $p=\pm (\pi/(2 L_0),\pi/(2 L_0),0)$ and $q=-p$, so that the corresponding lattice correction coincides with that of the static sector reported in Table~10 of Ref.~\cite{DallaBrida:2021ddx}.
For the $n=2$ sector, a numerical minimization shows that the minimum is reached for $p=-(\pi/(2 L_0),\pi/(2 L_0),0)$ and $q=(3 \pi/(2 L_0),3 \pi/(2 L_0),0)$ or vice versa~\cite{Rescigno:2026fba}.
The corresponding numerical values are listed in Table~\ref{tab:tree_level_improvement}.

\begin{table}[tb]
    \caption{Tree-level mesonic screening mass on the lattice for shift vector $\bs{\xi}=(1,0,0)$ in the Matsubara sectors \mbox{$n=0,1,2$} divided by $2\pi T$ for the values of $L_0/a$ considered in this work.}
    \label{tab:tree_level_improvement}
    \centering
    \begin{tabular}{cS[table-format=1.9{$\dots$}]S[table-format=1.9{$\dots$}]}
        \midrule\midrule
        {$L_0/a$} & {$m^{(0,1)}_{\mathrm{free}}(a)/2\pi T$} & {$m^{(2)}_{\mathrm{free}}(a)/2\pi T$}\\
        \midrule 
         4 & 0.932614077\dots & 1.492500210\dots \\
         6 & 0.967811412\dots & 1.686631416\dots \\
         8 & 0.981401809\dots & 1.793434314\dots \\
        10 & 0.987944825\dots & 1.855922459\dots \\
        \midrule\midrule
    \end{tabular}
\end{table}

\section{Matsubara projection for non-commensurate lattices}\label{app:residual_phase}

A generic phase of the correlator in Eq.~\eqref{eq:twopoint_lat} can be written, by using Eq.~\eqref{eq:lorentz_transf}, as
\begin{equation}
    p_0 x_0 + p_1 x_1 = \omega\, x_0' + k\, x_1'\, ,
\end{equation}
where $p_\mu$ are the momentum components along the lattice axes, and $\omega=\gamma\lp p_0+\xi p_1\rp$ and $k=\gamma\lp p_1-\xi p_0\rp$ are the frequency and the momentum along $x_1'$ in the rest frame.
The momenta compatible with the shifted boundary conditions form a lattice in the $(p_0,p_1)$ plane~\cite{Giusti:2012yj}.
Since the phase $\phi_n(x_\transverse)=\omega_n x_0'$ in Eq.~\eqref{eq:twopoint_lat} is a pure rest-frame frequency, it is always compatible with the boundary conditions in the shifted direction, but it is periodic along $x_1$ only if
\begin{equation}\label{eq:commensurability}
    n R\in\mathbb{Z}\, , \qquad R\equiv\frac{\gamma^2 \xi L}{L_0}\, .
\end{equation}
For $\bs{\xi}=(1,0,0)$ and $L/a=288$ this holds for $L_0/a=4,6,8$, but not for $L_0/a=10$ where $R=14.4$.
On the latter lattices there is therefore no zero-momentum correlator in the sectors $n=1,2$: the sum over $x_\transverse$ no longer selects a single sector.

To address this, on the $L_0/a=10$ lattices we replace $\phi_n$ with
\begin{equation}\label{eq:phase_corrected}
    \phi^{\rm c}_n(x_\transverse) = \phi_n(x_\transverse) - \frac{2\pi r_n}{L}\lp x_1-\xi x_0\rp = \omega_n x_0' - k_n x_1'\, ,
\end{equation}
where $r_n=nR-\mathrm{round}(nR)$ and $k_n=2\pi r_n/(\gamma L)$, and we use it consistently in Eqs.~\eqref{eq:twopoint_lat}, \eqref{eq:rscorr} and \eqref{eq:diraceq_nonstat}.
This selects exactly the Matsubara frequency $\omega_n$ with the smallest allowed momentum $k_n$ along $x_1'$, orthogonal to the direction in which the screening masses are extracted.
For $L_0/a=10$, $r_1=0.4$ and $r_2=-0.2$, so that $k_n/2\pi T=r_nL_0/(\gamma^2L)$ is given in Table~\ref{tab:k_n}, together with its lattice counterparts.

\begin{table}[t]
    \caption{Momentum $k_n$ along $x_1'$ in units of $2\pi T$ for $L_0/a=10$ and $\bs\xi=(1,0,0)$, using the continuum momentum or the lattice one, $\hat k_n=-\gamma\big[(\hat p_1-\xi\hat p_0)\big|_{\phi^{\rm c}_n}-(\hat p_1-\xi\hat p_0)\big|_{\phi_n}\big]$ with $a\hat p_\mu=2\sin(ap_\mu/2)$.}
    \label{tab:k_n}
    \centering
    \begin{tabular}{lS[table-format=-1.5]S[table-format=-1.5]}
        \midrule\midrule
        & {$k_1/2\pi T$} & {$k_2/2\pi T$}\\
        \midrule
        continuum $k_n$ & 0.02778 & -0.01389 \\
        lattice $\hat k_n$ & 0.02744 & -0.01321 \\
        \midrule\midrule
    \end{tabular}
\end{table}

The momentum $k_n$ shifts the screening masses.
Assuming the continuum dispersion relation, a small transverse momentum $k$ moves the screening mass by
\begin{equation}
    \delta m^{(n)}_{\genericOp} \simeq \frac{k_n^2}{2\, m^{(n)}_{\genericOp}}\, .
\end{equation}
The shift is largest close to the free values: with the tree-level masses in Table~\ref{tab:tree_level_improvement} we obtain $\delta m^{(1)}_{\mathrm{free}}/2\pi T\simeq 3.9\times 10^{-4}$ and $\delta m^{(2)}_{\mathrm{free}}/2\pi T\simeq 5.2\times 10^{-5}$.
Using the lattice momentum $\hat k_n$ instead of $k_n$, see Table~\ref{tab:k_n}, changes the shift by at most $10\%$.
Before the continuum extrapolation we subtract $\delta m^{(n)}_{\genericOp}$, computed with the measured mass, from $m^{(n)}_{\genericOp}$ on the $L_0=10a$ ensembles.
In all cases, the correction is negligible compared with the statistical error.

\raggedbottom

\section{Continuum-limit tables}\label{sec:cont_table}

In this appendix we report the parameters of the combined fits in $\hat g(T)$ and $a/L_0$ used for the final continuum extrapolations in Section~\ref{sec:results}.
The preferred fit strategy, either \textsc{mod} or \textsc{cut}, is indicated for each channel.
Tables~\ref{tab:cont_temp_PVTV0w0}, \ref{tab:cont_temp_PVTV0w1} and \ref{tab:cont_temp_PVTV0w2} refer to the sectors $n=0,1,2$ respectively, and for each of the $P$, $\Vt$ and $V_0$ channels they list the perturbative coefficient $b_2$, the fitted $b_3$ and $b_4$ with their correlation, the discretization coefficients $d^{\mathrm{X}}_{i,j}$ for the Wilson (W) and Lüscher-Weisz (LW) gauge actions, and the $\chi^2/\mathrm{d.o.f.}$ of the fit.
The results for the static hyperfine splitting are shown in Table~\ref{tab:cont_temp_split}.

\begin{table}[H]
    \caption{%
        Results of the combined global fit for the $P$, $\Vt$ and $V_0$ channels in the static sector.
        The labels \textsc{mod} and \textsc{cut} identify the preferred fit strategies described in the main text.
        The parameter $b_2$ is fixed to its perturbative value~\cite{Laine:2003bd,Brandt:2014uda}.
    }
    \label{tab:cont_temp_PVTV0w0}
    \centering

    \begin{tabular}{c *{3}{S[table-format=+1.6{$\dots$},table-align-text-after=false,table-align-uncertainty=false]}}
        \midrule\midrule
         & \multicolumn{1}{c}{$P,\ n=0$} & \multicolumn{1}{c}{$\Vt,\ n=0$} & \multicolumn{1}{c}{$V_0,\ n=0$}\\
        Type: & {\textsc{mod}} & {\textsc{mod}} & {\textsc{cut}}\\
        \toprule
        $b_2$                     &  0.032739\dots & 0.032739\dots &  0.071877\dots \\
        $b_3$                     &  0.009(3)      & 0.005(3)      &  0.059(16)     \\
        $b_4$                     & -0.0209(23)    & -0.0107(22)   & -0.028(13)     \\
        $\mathrm{corr}(b_3, b_4)$ & -0.9945        & -0.9936       & -0.9942        \\
        \midrule
        $d_{2,2}^\mathrm{W}$      &  0.26(23) &  0.27(22) & -0.4(1.0) \\
        $d_{2,2}^\mathrm{LW}$     &  0.6(6)   &  0.3(5)   &  1(2)     \\
        $d_{2,3}^\mathrm{W}$      & -0.03(20) & -0.05(19) &  0.25(85) \\
        $d_{2,3}^\mathrm{LW}$     & -0.3(5)   & -0.1(3)   & -1(1)     \\
        \midrule
        $\chi^2/\mathrm{d.o.f.}$  &  0.77     &  1.15     &  0.76     \\
        \midrule\midrule
    \end{tabular}
\end{table}

\begin{table}[H]
    \caption{%
        Final combined global fits for the $P$, $\Vt$ and $V_0$ channels in the $n=1$ sector.
        The fit strategy is indicated for each channel.
    }
    \label{tab:cont_temp_PVTV0w1}
    \centering
    \begin{tabular}{c *{3}{S[table-format=+1.6{$\dots$},table-align-text-after=false,table-align-uncertainty=false,retain-negative-zero]}}
        \midrule\midrule
         & \multicolumn{1}{c}{$P,\ n=1$} & \multicolumn{1}{c}{$V_\transverse,\ n=1$} & \multicolumn{1}{c}{$V_0,\ n=1$}\\
        Type: & {\textsc{cut}}  & {\textsc{cut}} & {\textsc{mod}}\\
        \midrule
        $b_2$                      &  0.074840\dots &  0.074840\dots &  0.053347\dots \\
        $b_3$                      &  0.083(19)     &  0.11(3)       &  0.0301(25)    \\
        $b_4$                      & -0.037(16)     & -0.049(22)     & -0.0200(21)    \\
        $\mathrm{corr}(b_3, b_4)$  & -0.9931        & -0.9936        & -0.9940        \\
        \midrule
        $d_{2,2}^\mathrm{W}$       &  1.1(1.0) & -0(1) & -0.23(15) \\
        $d_{2,2}^\mathrm{LW}$      & -1(2)     & -3(2) & -1.15(43) \\
        $d_{2,3}^\mathrm{W}$       & -1.1(8)   & -0(1) &  0.20(13) \\
        $d_{2,3}^\mathrm{LW}$      &  0(1)     &  2(2) &  0.84(31) \\
        \midrule
        $\chi^2/{\mathrm{d.o.f.}}$ &  1.06     &  0.45 &  0.99     \\
        \midrule\midrule
    \end{tabular}%
\end{table}

\newpage

\begin{table}[H]
    \caption{%
        Final combined global fits for the $P$, $\Vt$ and $V_0$ channels in the $n=2$ sector.
        The fit strategy is indicated for each channel.
    }
    \label{tab:cont_temp_PVTV0w2}
    \centering
    \begin{tabular}{c *{3}{S[table-format=+2.5{$\dots$},table-align-text-after=false,table-align-uncertainty=false]}}
        \midrule\midrule
         & \multicolumn{1}{c}{$P,\ n=2$} & \multicolumn{1}{c}{$\Vt,\ n=2$}& \multicolumn{1}{c}{$V_0,\ n=2$}\\
         & {\textsc{cut}} & {\textsc{cut}} & {\textsc{cut}}  \\
        \toprule
        $b_2$                      &  0.06315\dots &  0.06315\dots & 0.04327\dots \\
        $b_3$                      &  0.66(23)     &  1.00(24)     &  0.34(8)     \\
        $b_4$                      & -0.39(19)     & -0.65(19)     & -0.21(6)     \\
        $\mathrm{corr}(b_3, b_4)$  & -0.9943       & -0.9938       & -0.9947      \\
        \midrule
        $d_{2,2}^\mathrm{W}$       &  -4(14) & -26(15) &  -6(5) \\
        $d_{2,2}^\mathrm{LW}$      & -26(22) & -45(29) & -10(8) \\
        $d_{2,3}^\mathrm{W}$       &   0(11) &  19(13) &   3(4) \\
        $d_{2,3}^\mathrm{LW}$      &  17(16) &  32(21) &   6(6) \\
        \midrule
        $\chi^2/{\mathrm{d.o.f.}}$ &   0.36  &   0.52  &   0.20 \\
        \midrule\midrule
    \end{tabular}
\end{table}

\begin{table}[H]
    \caption{%
        Results of the combined global fit for the static hyperfine splitting.
        The parameter $s_4$ is fixed to its perturbative value.
    }
    \label{tab:cont_temp_split}
    \centering
    \begin{tabular}{cS[table-format=+1.6{$\dots$},table-align-text-after=false,table-align-uncertainty=false]}
        \midrule\midrule
        & {Hyperfine splitting}\\
        Type: & {\textsc{mod}}\\
        \toprule
        $s_4$                     &  0.002376\dots\\
        $s_5$                     &  0.0058(5)\\
        $s_6$                     & -0.0016(4)\\
        $\mathrm{corr}(s_5, s_6)$ & -0.9946\\
        \midrule
        $d_{2,4}^\mathrm{W}$      & -0.03(4)\\
        $d_{2,4}^\mathrm{LW}$     & -0.21(10)\\
        $d_{2,5}^\mathrm{W}$      &  0.02(3)\\
        $d_{2,5}^\mathrm{LW}$     &  0.14(8)\\
        \midrule
        $\chi^2/\mathrm{d.o.f.}$  &  1.30\\
        \midrule\midrule
    \end{tabular}
\end{table}

\section{Raw data}\label{sec:raw_data}

In this appendix we report $m^{(n)}_P$, $m^{(n)}_{V_\transverse}$, $m^{(n)}_{V_0}$, and the splitting $m^{(n)}_{\Vt} - m^{(n)}_P$  in units of $2\pi T$ for all lattice spacings and temperatures computed on each lattice as described in Section~\ref{sec:effmass}.
The results for the three Matsubara sectors $n=0,1$ and $2$ are given in Tables~\ref{tab:raw_data_n0}, \ref{tab:raw_data_n1} and \ref{tab:raw_data_n2}, respectively.

\begin{table}[H]
    \caption{%
        Mesonic screening masses in the static $n=0$ sector for all lattice spacings at temperatures $T_0-T_{11}$.
        We report data for the pseudoscalar $P$, transverse $\Vt$ and compact $V_0$ vector channels and the splitting $m^{(0)}_{\Vt} - m^{(0)}_P$ in units of  $2\pi T$.
    \label{tab:raw_data_n0}}
    \centering
    \begin{ruledtabular}
    \begin{tabular}{
        cc
        S[table-format=1.5(2)]
        S[table-format=1.5(2)]
        S[table-format=1.4(2)]
        S[table-format=1.5(2)]
    }
    \multicolumn{6}{c}{Static sector ($n=0$)}\\
    \midrule
    {$T$}
        & {$L_0/a$}
        & {$\displaystyle\frac{m^{(0)}_P}{2\pi T}$}
        & {$\displaystyle\frac{m^{(0)}_{V_\transverse}}{2\pi T}$}
        & {$\displaystyle\frac{m^{(0)}_{V_0}}{2\pi T}$}
        & {$\displaystyle\frac{m^{(0)}_{\Vt}-m^{(0)}_P}{2\pi T}$}
        \\
    \midrule
    \multirow{2}{*}{$T_0$}%
    & 4 & 0.96491(5) & 0.97065(6) & 0.973(6) & 0.00574(3) \\
    & 6 & 0.99375(22) & 0.99957(21) & 1.059(5) & 0.00582(16) \\
\midrule
\multirow{4}{*}{$T_1$}%
    & 4 & 0.96639(8) & 0.97319(10) & 0.976(4) & 0.00680(3) \\
    & 6 & 0.99502(17) & 1.00195(19) & 1.067(5) & 0.00694(4) \\
    & 8 & 1.0064(5) & 1.0136(5) & 1.093(7) & 0.00720(7) \\
    & 10 & 1.0115(3) & 1.0187(4) & 1.095(6) & 0.00721(10) \\
\midrule
\multirow{4}{*}{$T_2$}%
    & 4 & 0.96702(6) & 0.97480(9) & 0.9772(24) & 0.00778(4) \\
    & 6 & 0.99457(20) & 1.0022(3) & 1.068(9) & 0.00760(10) \\
    & 8 & 1.0056(4) & 1.0134(4) & 1.092(3) & 0.00793(11) \\
    & 10 & 1.0111(4) & 1.0188(5) & 1.096(5) & 0.00771(15) \\
\midrule
\multirow{4}{*}{$T_3$}%
    & 4 & 0.96771(7) & 0.97660(10) & 0.979(3) & 0.00887(6) \\
    & 6 & 0.99540(19) & 1.00427(23) & 1.077(7) & 0.00888(7) \\
    & 8 & 1.0064(3) & 1.0157(3) & 1.095(6) & 0.00932(9) \\
    & 10 & 1.0114(3) & 1.0204(5) & 1.114(7) & 0.00938(9) \\
\midrule
\multirow{4}{*}{$T_4$}%
    & 4 & 0.96864(6) & 0.97905(8) & 0.982(3) & 0.01041(4) \\
    & 6 & 0.99579(15) & 1.0063(3) & 1.0950(25) & 0.01053(13) \\
    & 8 & 1.0059(3) & 1.01651(21) & 1.107(6) & 0.01061(10) \\
    & 10 & 1.0104(3) & 1.0208(4) & 1.119(4) & 0.01045(14) \\
\midrule
\multirow{4}{*}{$T_5$}%
    & 4 & 0.96889(12) & 0.98101(12) & 0.985(3) & 0.01212(7) \\
    & 6 & 0.99604(11) & 1.00859(15) & 1.102(7) & 0.01254(10) \\
    & 8 & 1.00661(17) & 1.01944(22) & 1.113(5) & 0.01282(12) \\
    & 10 & 1.0112(3) & 1.0241(4) & 1.131(5) & 0.01291(12) \\
\midrule
\multirow{4}{*}{$T_6$}%
    & 4 & 0.96886(6) & 0.98350(9) & 0.987(5) & 0.01464(6) \\
    & 6 & 0.99533(13) & 1.01036(17) & 1.117(4) & 0.01503(11) \\
    & 8 & 1.00479(15) & 1.01971(20) & 1.134(5) & 0.01492(12) \\
    & 10 & 1.0090(3) & 1.0240(4) & 1.132(6) & 0.01500(16) \\
\midrule
\multirow{4}{*}{$T_7$}%
    & 4 & 0.96846(12) & 0.98683(9) & 0.990(4) & 0.01830(23) \\
    & 6 & 0.99328(13) & 1.01185(17) & 1.11(3) & 0.01857(12) \\
    & 8 & 1.00358(22) & 1.02249(22) & 1.135(6) & 0.0189(3) \\
    & 10 & 1.0062(3) & 1.0244(4) & 1.149(6) & 0.01824(24) \\
\midrule
\multirow{4}{*}{$T_8$}%
    & 4 & 0.96629(11) & 0.98957(16) & 0.998(9) & 0.02328(14) \\
    & 6 & 0.99087(20) & 1.0142(6) & 1.136(13) & 0.0234(4) \\
    & 8 & 0.99980(20) & 1.0226(3) & 1.157(14) & 0.02293(19) \\
    & 10 & 1.0056(4) & 1.0290(3) & 1.162(6) & 0.02341(19) \\
\midrule
\multirow{3}{*}{$T_9$}%
    & 4 & 0.96737(10) & 0.9884(5) & 0.998(7) & 0.02107(12) \\
    & 6 & 0.99150(20) & 1.0138(3) & 1.143(8) & 0.0223(5) \\
    & 8 & 1.0005(3) & 1.0236(4) & 1.168(7) & 0.0231(3) \\
\midrule
\multirow{3}{*}{$T_{10}$}%
    & 4 & 0.96394(10) & 0.9915(5) & 0.994(10) & 0.0275(5) \\
    & 6 & 0.98693(19) & 1.0154(3) & 1.153(11) & 0.0285(3) \\
    & 8 & 0.9945(3) & 1.0239(6) & 1.186(7) & 0.0295(6) \\
\midrule
\multirow{3}{*}{$T_{11}$}%
    & 4 & 0.95684(11) & 0.9935(6) & 1.000(12) & 0.0366(6) \\
    & 6 & 0.97749(17) & 1.0166(8) & 1.173(9) & 0.0391(7) \\
    & 8 & 0.9848(4) & 1.0239(6) & 1.198(11) & 0.0393(3)

    \end{tabular}
    \end{ruledtabular}
\end{table}

\begin{table}[H]
    \caption{%
        As in Table~\ref{tab:raw_data_n0} but for the $n=1$ sector.
        For the $L_0=10a$ lattices, the effective mass is measured at a small non-zero momentum $k_1$ along the transverse direction, see Appendix~\ref{app:residual_phase}.
    }
    \label{tab:raw_data_n1}
    \centering
    \begin{ruledtabular}
    \begin{tabular}{
        cc
        S[table-format=1.3(2)]
        S[table-format=1.3(2)]
        S[table-format=1.5(2)]
        S[table-format=+1.4(2)]
    }
    \multicolumn{6}{c}{Non-static sector ($n=1$)}\\
    \midrule
    {$T$} & {$L_0/a$} & {$\displaystyle\frac{m^{(1)}_P}{2\pi T}$} & {$\displaystyle\frac{m^{(1)}_{V_\transverse}}{2\pi T}$} 
    & {$\displaystyle\frac{m^{(1)}_{V_0}}{2\pi T}$} & {$\displaystyle\frac{m^{(1)}_{\Vt}-m^{(1)}_P}{2\pi T}$} \\
    \midrule
    \multirow{2}{*}{$T_0$}%
    & 4 & 1.036(3) & 1.033(5) & 0.99479(23) & -0.0006(24) \\
    & 6 & 1.089(3) & 1.094(5) & 1.0278(8) & 0.000(3) \\
\midrule
\multirow{4}{*}{$T_1$}%
    & 4 & 1.036(3) & 1.041(4) & 0.99911(22) & -0.0011(17) \\
    & 6 & 1.091(3) & 1.092(6) & 1.03321(21) & 0.0029(19) \\
    & 8 & 1.105(4) & 1.111(7) & 1.0472(5) & 0.0018(22) \\
    & 10 & 1.121(6) & 1.135(9) & 1.0551(6) & 0.002(10) \\
\midrule
\multirow{4}{*}{$T_2$}%
    & 4 & 1.047(6) & 1.043(5) & 1.00262(23) & -0.002(5) \\
    & 6 & 1.085(16) & 1.101(19) & 1.0356(10) & 0.004(10) \\
    & 8 & 1.103(8) & 1.114(12) & 1.0502(7) & 0.0012(19) \\
    & 10 & 1.115(12) & 1.132(11) & 1.0586(7) & 0.007(8) \\
\midrule
\multirow{4}{*}{$T_3$}%
    & 4 & 1.051(12) & 1.056(14) & 1.0060(4) & -0.002(5) \\
    & 6 & 1.105(5) & 1.114(7) & 1.0404(7) & 0.004(4) \\
    & 8 & 1.122(7) & 1.137(11) & 1.0549(5) & 0.003(7) \\
    & 10 & 1.127(7) & 1.136(12) & 1.0606(11) & 0.005(8) \\
\midrule
\multirow{4}{*}{$T_4$}%
    & 4 & 1.061(9) & 1.069(12) & 1.0108(4) & -0.002(10) \\
    & 6 & 1.123(5) & 1.127(9) & 1.0466(5) & -0.001(9) \\
    & 8 & 1.132(7) & 1.144(15) & 1.0582(11) & 0.002(5) \\
    & 10 & 1.144(5) & 1.156(12) & 1.0651(8) & 0.003(6) \\
\midrule
\multirow{4}{*}{$T_5$}%
    & 4 & 1.061(19) & 1.065(8) & 1.0171(5) & -0.003(7) \\
    & 6 & 1.124(7) & 1.132(7) & 1.0517(6) & -0.000(6) \\
    & 8 & 1.142(7) & 1.149(12) & 1.0645(12) & 0.004(4) \\
    & 10 & 1.149(9) & 1.156(15) & 1.0722(7) & 0.003(8) \\
\midrule
\multirow{4}{*}{$T_6$}%
    & 4 & 1.080(12) & 1.069(14) & 1.0221(14) & -0.012(9) \\
    & 6 & 1.139(7) & 1.147(13) & 1.0576(7) & 0.003(11) \\
    & 8 & 1.157(9) & 1.16(3) & 1.0696(12) & 0.0003(9) \\
    & 10 & 1.171(10) & 1.178(10) & 1.0759(12) & 0.007(7) \\
\midrule
\multirow{4}{*}{$T_7$}%
    & 4 & 1.096(8) & 1.094(6) & 1.0292(6) & -0.005(5) \\
    & 6 & 1.158(5) & 1.173(5) & 1.0657(6) & -0.001(8) \\
    & 8 & 1.166(9) & 1.183(7) & 1.0783(8) & 0.008(6) \\
    & 10 & 1.174(12) & 1.181(15) & 1.0831(9) & 0.005(9) \\
\midrule
\multirow{4}{*}{$T_8$}%
    & 4 & 1.102(12) & 1.095(15) & 1.0375(3) & -0.004(5) \\
    & 6 & 1.152(10) & 1.174(20) & 1.0738(9) & -0.000(11) \\
    & 8 & 1.180(10) & 1.195(22) & 1.0857(7) & 0.005(18) \\
    & 10 & 1.194(13) & 1.218(15) & 1.0936(11) & 0.005(12) \\
\midrule
\multirow{3}{*}{$T_9$}%
    & 4 & 1.109(13) & 1.102(12) & 1.0354(3) & -0.001(6) \\
    & 6 & 1.176(6) & 1.181(10) & 1.0701(15) & 0.004(5) \\
    & 8 & 1.201(9) & 1.208(15) & 1.0863(10) & 0.006(13) \\
\midrule
\multirow{3}{*}{$T_{10}$}%
    & 4 & 1.142(8) & 1.140(7) & 1.0446(7) & 0.000(6) \\
    & 6 & 1.167(9) & 1.18(3) & 1.0822(11) & -0.016(22) \\
    & 8 & 1.212(12) & 1.232(11) & 1.0970(15) & 0.001(20) \\
\midrule
\multirow{3}{*}{$T_{11}$}%
    & 4 & 1.151(10) & 1.147(14) & 1.0539(10) & -0.002(15) \\
    & 6 & 1.225(7) & 1.244(6) & 1.0951(7) & 0.02(4) \\
    & 8 & 1.232(15) & 1.259(19) & 1.1084(14) & 0.011(13)

    \end{tabular}
    \end{ruledtabular}
\end{table}

\begin{table}[H]
    \caption{%
        As in Table~\ref{tab:raw_data_n0} but for the $n=2$ sector.
        For the $L_0=10a$ lattices, the effective mass is measured at a small non-zero momentum $k_2$ along the transverse direction, see Appendix~\ref{app:residual_phase}.
    }
    \label{tab:raw_data_n2}
    \centering
    \begin{ruledtabular}
    \begin{tabular}{
        cc
        S[table-format=1.2(2)]
        S[table-format=1.2(2)]
        S[table-format=1.3(2)]
        S[table-format=+1.3(2)]
    }
    \multicolumn{6}{c}{Non-static sector ($n=2$)}\\
    \midrule
    {$T$} & {$L_0/a$} & {$\displaystyle\frac{m^{(2)}_P}{2\pi T}$} & {$\displaystyle\frac{m^{(2)}_{V_\transverse}}{2\pi T}$} 
    & {$\displaystyle\frac{m^{(2)}_{V_0}}{2\pi T}$} & {$\displaystyle\frac{m^{(2)}_{\Vt}-m^{(2)}_P}{2\pi T}$} \\
    \midrule
    \multirow{2}{*}{$T_0$}%
    & 4 & 1.61(6) & 1.61(8) & 1.61(3) & 0.010(11) \\
    & 6 & 1.95(11) & 1.94(14) & 1.81(5) & -0.012(23) \\
\midrule
\multirow{4}{*}{$T_1$}%
    & 4 & 1.64(5) & 1.68(6) & 1.599(24) & 0.007(25) \\
    & 6 & 1.95(6) & 1.96(8) & 1.80(3) & 0.018(8) \\
    & 8 & 2.01(13) & 2.07(17) & 1.92(4) & 0.031(22) \\
    & 10 & 2.25(6) & 2.27(5) & 2.03(3) & 0.027(12) \\
\midrule
\multirow{4}{*}{$T_2$}%
    & 4 & 1.61(8) & 1.61(7) & 1.60(3) & -0.001(10) \\
    & 6 & 1.88(10) & 1.87(12) & 1.81(4) & -0.01(7) \\
    & 8 & 2.02(11) & 1.95(13) & 1.92(4) & 0.02(3) \\
    & 10 & 2.12(9) & 2.03(15) & 2.02(3) & 0.032(4) \\
\midrule
\multirow{4}{*}{$T_3$}%
    & 4 & 1.65(6) & 1.66(7) & 1.60(3) & 0.015(14) \\
    & 6 & 1.91(10) & 1.87(10) & 1.81(4) & -0.001(19) \\
    & 8 & 2.06(12) & 2.09(16) & 1.95(4) & 0.037(17) \\
    & 10 & 2.14(8) & 2.20(8) & 2.041(21) & 0.041(8) \\
\midrule
\multirow{4}{*}{$T_4$}%
    & 4 & 1.69(7) & 1.66(7) & 1.604(18) & -0.04(4) \\
    & 6 & 1.94(10) & 1.94(14) & 1.81(3) & -0.00(4) \\
    & 8 & 2.10(12) & 2.10(12) & 1.93(4) & -0.03(3) \\
    & 10 & 2.17(9) & 2.21(11) & 2.041(25) & 0.041(7) \\
\midrule
\multirow{4}{*}{$T_5$}%
    & 4 & 1.66(9) & 1.65(8) & 1.633(22) & 0.010(20) \\
    & 6 & 1.91(9) & 1.98(13) & 1.84(4) & -0.00(5) \\
    & 8 & 2.04(12) & 2.11(15) & 1.94(4) & 0.04(3) \\
    & 10 & 2.23(7) & 2.30(8) & 2.033(25) & 0.053(7) \\
\midrule
\multirow{4}{*}{$T_6$}%
    & 4 & 1.71(7) & 1.67(7) & 1.61(4) & -0.040(20) \\
    & 6 & 2.00(8) & 2.06(7) & 1.84(3) & 0.018(15) \\
    & 8 & 2.04(8) & 2.10(15) & 1.95(4) & 0.016(24) \\
    & 10 & 2.23(9) & 2.31(8) & 2.05(3) & 0.046(14) \\
\midrule
\multirow{4}{*}{$T_7$}%
    & 4 & 1.70(8) & 1.72(7) & 1.60(4) & 0.05(4) \\
    & 6 & 2.01(9) & 2.10(10) & 1.84(4) & 0.07(5) \\
    & 8 & 2.11(12) & 2.11(16) & 1.96(4) & 0.016(15) \\
    & 10 & 2.30(8) & 2.33(8) & 2.063(25) & 0.044(11) \\
\midrule
\multirow{4}{*}{$T_8$}%
    & 4 & 1.67(9) & 1.72(11) & 1.63(3) & 0.029(11) \\
    & 6 & 1.94(9) & 2.05(12) & 1.86(3) & 0.07(11) \\
    & 8 & 2.10(10) & 2.04(13) & 1.96(4) & 0.01(4) \\
    & 10 & 2.20(8) & 2.31(9) & 2.055(21) & 0.061(20) \\
\midrule
\multirow{3}{*}{$T_9$}%
    & 4 & 1.67(7) & 1.63(6) & 1.64(3) & -0.001(11) \\
    & 6 & 1.99(9) & 1.91(14) & 1.86(4) & 0.010(20) \\
    & 8 & 2.20(12) & 2.30(15) & 1.95(4) & 0.047(15) \\
\midrule
\multirow{3}{*}{$T_{10}$}%
    & 4 & 1.71(5) & 1.67(6) & 1.652(21) & -0.001(12) \\
    & 6 & 1.99(9) & 2.00(13) & 1.86(3) & 0.01(3) \\
    & 8 & 2.19(15) & 2.21(15) & 2.00(3) & 0.056(14) \\
\midrule
\multirow{3}{*}{$T_{11}$}%
    & 4 & 1.72(8) & 1.71(9) & 1.670(14) & 0.020(15) \\
    & 6 & 2.08(7) & 2.11(10) & 1.86(3) & 0.04(5) \\
    & 8 & 2.18(15) & 2.04(13) & 1.99(4) & -0.00(6)

    \end{tabular}
    \end{ruledtabular}
\end{table}

\flushbottom
\clearpage
\bibliography{bibliography.bib}

\end{document}